\pdfoutput=1
\documentclass[letterpaper,twocolumn,10pt]{article}
\usepackage{usenix}

\usepackage{amsmath,amssymb,amsthm}
\usepackage{booktabs,array,tabularx,graphicx,tikz}
\usetikzlibrary{arrows.meta,positioning,calc}
\usepackage{enumitem,needspace,placeins}

\definecolor{ink}{HTML}{132F3A}
\definecolor{pine}{HTML}{006257}
\definecolor{rust}{HTML}{913D24}
\definecolor{ochre}{HTML}{B36A1F}
\definecolor{slate}{HTML}{3B5B7C}
\definecolor{fog}{HTML}{E5EFEC}
\definecolor{soft}{HTML}{536871}

\hypersetup{
  bookmarksnumbered=true,
  pdfdisplaydoctitle=true,
  pdftitle={CrossRead: Verifying Both Sides of an Update in Private Set Intersection},
  pdfauthor={Zhiyi Li, Tianpei Lu, Zhan Qin, Yuejin Du, Kui Ren},
  pdfsubject={Private set intersection with verifiable bilateral updates},
  pdfkeywords={updatable private set intersection, committed sets, input consistency, public verification}
}
\setlist{leftmargin=1.4em,topsep=3pt,itemsep=2pt,parsep=0pt}
\newcommand{\lead}[1]{\par\smallskip\noindent\textbf{#1.}\enspace}
\newcommand{\F}{\mathbb F_p}
\newcommand{\GG}{\mathbb G}
\newcommand{\A}{P_0}
\newcommand{\B}{P_1}
\newcommand{\U}{\mathcal U}
\newcommand{\Del}{\mathcal D}
\newcommand{\Ins}{\mathcal I}
\newcommand{\Com}{\mathsf{Com}}
\newcommand{\Adv}{\operatorname{Adv}}
\newcommand{\ip}[2]{\langle #1,#2\rangle}
\newcommand{\crd}{\textsc{CrossRead}}
\newcommand{\code}[1]{\texttt{#1}}
\newcommand{\yes}{\textcolor{pine}{\checkmark}}
\newcommand{\no}{\textcolor{soft}{--}}

\newtheorem{definition}{Definition}
\newtheorem{theorem}{Theorem}
\newtheorem{lemma}[theorem]{Lemma}
\newtheorem{corollary}[theorem]{Corollary}
\begin{document}
\date{}
\title{\Large \bf CrossRead: Verifying Both Sides of an Update\\in Private Set Intersection}
\author{%
\setlength{\tabcolsep}{12pt}%
\begin{tabular}{ccc}
{\rm Zhiyi Li} & {\rm Tianpei Lu}\thanks{Corresponding author.} & {\rm Zhan Qin} \\[-1pt]
{\normalfont\small\ttfamily litchili@zju.edu.cn} & {\normalfont\small\ttfamily lutianpei@zju.edu.cn} & {\normalfont\small\ttfamily qinzhan@zju.edu.cn} \\[7pt]
\multicolumn{3}{c}{%
  \begin{tabular}{cc}
  {\rm Yuejin Du} & {\rm Kui Ren} \\[-1pt]
  {\normalfont\small\ttfamily du\_yuejin@zju.edu.cn} & {\normalfont\small\ttfamily kuiren@zju.edu.cn}
  \end{tabular}%
} \\[8pt]
\multicolumn{3}{c}{\normalsize\itshape Zhejiang University, Hangzhou, China}
\end{tabular}%
}
\maketitle

\begin{abstract}
Dynamic private set intersection (PSI) protocols reduce per-epoch overhead on evolving datasets, yet decouple incremental updates from input consistency, allowing a corrupted sender to omit matches by evaluating on a chosen subset of its committed database. We study verifiable bilateral updates in PSI over a public address universe of size $N=n^2$, where both parties apply fixed-size simultaneous substitutions ($m/2$ deletions and $m/2$ insertions per epoch), the updated intersection is delivered solely to the receiver, and an external auditor performs public verification of committed state transitions and intersection correctness under one static corruption.
We introduce \crd{}, which partitions the receiver's revised set into retained records and newly inserted records. On retained records, the sender initiates authenticated private reads that identify which intersection bits the receiver must flip; on insertions, the receiver privately reads the post-edit sender bits. Row-keyed authentication tags and a publicly verifiable receipt bind hidden snapshot selections to the committed history. Following linear-cost registration, each update incurs $O((s+m)\sqrt{N})$ communication, $O(\sqrt{N})$ state accesses, and $\tilde{O}(\sqrt{N})$ prover and verifier computation for fixed batch size $m$ and refresh stride $s$. We formalize public audit completeness, public audit soundness, and active security with abort against one static corruption, proving security in the classical programmable random-oracle model under discrete-logarithm, decisional Diffie--Hellman, and collision-resistance assumptions via straight-line extraction.
At $N=2^{20}$, $2^{18}$ records per party, and $m=32$, each update transfers a fixed 4.69~MiB. Under eight worker threads per party across isolated containers, \crd{} reduces per-update communication by $10.6\times$ and runs $1.85\times$--$8.05\times$ faster across LAN and WAN links than re-executing PICS (USENIX Security~2026), while incremental public verification completes in 0.92~s.
\end{abstract}

\section{Introduction}\label{sec:intro}
Organizations sharing a common identifier registry frequently reconcile private watchlists against private inventories as both datasets change over time. Consider a regulatory body maintaining a list of flagged device identifiers and a fleet operator maintaining an active inventory over a shared address space. After each revision cycle in which both organizations add and remove records, the operator must obtain the exact updated intersection of flagged devices in its inventory, while an independent auditor must confirm that both organizations applied only permitted edits to their committed datasets. Revealing the underlying lists, the edited identifiers, or even the intersection cardinality to third parties would compromise the confidentiality guarantees that motivate private set intersection (PSI)~\cite{meadows86,fnp04}.

In this evolving setting, standard maliciously secure PSI~\cite{rr17,prty20,rs21,rr22} guarantees truthful evaluation only for a single isolated call. A sender can execute honestly on an arbitrary subset of its records during a given epoch, making legitimate removal of a flagged entry indistinguishable from silently omitting that entry from a recipient's intersection. Enforcing accountability across updates requires binding every revision to the preceding cryptographic commitments on both sides, verifying that each party performed valid substitutions of the prescribed batch size, and proving that the delivered intersection reflects both complete post-edit sets.

Existing literature addresses orthogonal pieces of this requirement. \emph{Updatable PSI} (UPSI)~\cite{bmx,revisit,ste,circuit,symmetric} supports incremental additions and deletions with sublinear update work relative to total set size, yet existing constructions focus on semi-honest security and omit cryptographic enforcement of committed state transitions and public verification. \emph{Committed and authorized PSI}~\cite{ct10,falzon25,pics} enforces input consistency across executions; in particular, PICS~\cite{pics} binds reusable sets over VOLE-PSI with modest overhead. However, PICS targets static sets that must be recommitted upon modification, provides weak sender consistency where a sender may drop elements from its committed set, and keeps verification private to the two participants. Separately, publicly verifiable PSI constructions~\cite{jwp22} address third-party verification only for static single-shot intersections. Achieving incremental $O(\sqrt{N})$ updates, strong bilateral input consistency over evolving sets, and independent public auditability together remains unresolved.

\lead{Simultaneous bilateral updates}
When both parties edit their sets in the same epoch, straightforward incremental queries either miss newly created matches or reveal unauthorized sender edits. Consider $X=\{a,b,e,g\}$ and $Y=\{a,b,c,f\}$, where the sender $\A$ deletes $\{b,e\}$ and inserts $\{c,d\}$, while the receiver $\B$ deletes $\{a,f\}$ and inserts $\{d,e\}$. The intersection changes from $J=\{a,b\}$ to $J'=\{c,d\}$. Testing sender edits against the old receiver set $Y$ misses the new match $d$. Testing sender edits against the new receiver set $Y'$ both duplicates work on $d$ and leaks the sender's deletion of $e$, even though $e\notin J'$ and $\B$ is authorized to learn only a zero bit at $e$.

\crd{} resolves this conflict by partitioning the receiver's revised set $Y'$ into its retained subset $Y^-=Y\setminus\Del_1$ and its newly inserted subset $\Ins_1$. Addresses deleted by $\B$ are cleared locally. On $Y^-$, an address changes its intersection membership if and only if $\A$ toggled that address in the current epoch; a forward private read initiated by $\A$ against $Y^-$ therefore reveals precisely which retained intersection bits $\B$ must flip. On $\Ins_1$, a reverse private read initiated by $\B$ against $\A$'s final set $X'$ retrieves the exact post-edit sender bits. This disjoint partition prevents overlap between the two directions and matches the exact information reconstructible by a simulator from successive authorized intersections.

\lead{Authenticating hidden private reads}
Over a public address universe $\U=\{0,\ldots,N-1\}$ arranged as an $n\times n$ matrix ($N=n^2$), each party maintains row-wise Pedersen commitments~\cite{pedersen} paired with an encrypted rolling snapshot~\cite{elgamal} that refreshes $s$ consecutive rows per update. Private column queries~\cite{ko97} let a requester recover an updated entry by combining a cached snapshot ciphertext with a sparse delta reply evaluated over only the entries modified since that row's last refresh.

In the forward direction, an active sender must incorporate the cached snapshot ciphertext $D_{k_ji_j}$ at its hidden edited address $(k_j,i_j)$. Public linear checks on the query and reply arrays leave the sender free to substitute an unrelated cached cell, potentially suppressing a match. Re-checking the full snapshot would forfeit sublinear update cost. In \crd{}, $\B$ issues row-keyed algebraic authentication tags alongside its snapshot ciphertexts. Given a transcript-derived batching challenge, $\A$ aggregates the tags of its selected hidden cells into one group point $\Theta$. The receiver validates a single group equation under its secret authentication keys and publishes a zero-knowledge receipt tied to its fixed registration keys, enabling any public auditor to verify hidden selections while keeping all accessed addresses concealed.

\lead{Straight-line extraction and active security}
Because a corrupted receiver learns $J'$ before sending its final receipt, the simulator must extract $\B$'s edits in straight-line fashion prior to output release, avoiding rewinding across reactive updates. We construct a straight-line extractable proof system combining degree-three sum-check row folding~\cite{lfkn,bootle16,bulletproofs} with salted Reed--Solomon Merkle commitments~\cite{merkle,ligero} sampled at 48 positions~\cite{fs,br,afkr,rt}. Committing to both witness blocks and the terminal mask row prior to the sampling draw enables deterministic pre-draw extraction via polynomial interpolation. Rewriting the reply identity decouples the reduction from individual row exponents, yielding $n+1$ decisional Diffie--Hellman (DDH) transitions for active corruptions ($n+2$ for public transcript privacy) across the full multi-update session.

\lead{Contributions}
This paper makes three contributions to verifiable dynamic PSI over a dense public address space with fixed-size bilateral substitutions ($m/2$ deletions and $m/2$ insertions per party per epoch):
\begin{enumerate}
\item \textbf{Verifiable bilateral update protocol.} We formalize stateful bilateral-update PSI alongside public audit completeness, public audit soundness, and public transcript privacy, and construct \crd{}, achieving $O((s+m)\sqrt{N})$ update communication (4.69~MiB at $N=2^{20},m=32,s=2$) and bounded per-update state access while preventing silent sender omission and supporting independent public auditing.
\item \textbf{Straight-line proof system and security analysis.} We design a row-folding and Reed--Solomon sampling proof system—including a stripe-compressed edit proof—prove modular straight-line knowledge extraction, and establish both active simulation security with abort and public audit soundness in the programmable random-oracle model.
\item \textbf{Implementation and evaluation.} We implement \crd{} in Rust over the Pallas curve with parallel signed-digit Pippenger multi-scalar multiplication (MSM)~\cite{pippenger}, cached affine bases, batched baby-step giant-step decoding, and randomized verifier batching. Across isolated two-container LAN and WAN experiments at $w=2^{18}$ and $m=32$, \crd{} transfers 4.69~MiB per update, delivers updates in 3.84~s (LAN, 8 threads) to 11.75~s (5~Mbps WAN), sustains stable latency across a 512-update rotation, reduces communication by $10.6\times$ and runtime by $1.85\times$--$8.05\times$ relative to PICS~\cite{pics} at 8 threads (widening to $16.4\times$ bandwidth and $5.51\times$ LAN speedup at $N=2^{22}, w=2^{20}$), and runs $11.1\times$ faster single-threaded on LAN ($9.59\times$ on WAN-50) than BMSTZ24~\cite{revisit}.
\end{enumerate}

\section{Background and Problem Formulation}\label{sec:model}

\subsection{Related Work and Positioning}\label{sec:related}
Private set intersection originated with Diffie--Hellman matchmaking~\cite{meadows86} and oblivious polynomial evaluation~\cite{fnp04}. Modern static PSI achieves high throughput via oblivious transfer (OT) extension~\cite{psz14}, batched oblivious pseudorandom functions (OPRFs)~\cite{kkrt16,cm20}, oblivious key-value stores (OKVS)~\cite{prty20,gprty21,bpsy23}, and silent vector oblivious linear evaluation (VOLE)~\cite{rs21,rr22}. Unbalanced PSI leverages homomorphic encryption~\cite{clr17,cong21}, while Circuit-PSI computes symmetric functions over intersections with linear communication~\cite{psty19}. Maliciously secure static PSI~\cite{rr17,prty20,rs21,rr22} enforces honest evaluation on each single call, leaving input consistency across evolving epochs unconstrained.

\emph{Updatable PSI} maintains intersections over evolving datasets. Badrinarayanan, Miao, and Xie~\cite{bmx} introduced UPSI for additions and periodic weak deletions. Badrinarayanan et al.~\cite{revisit} (BMSTZ24) introduced arbitrary deletions, extended functionalities, and worst-case bounds from Paillier-encrypted trees and garbled circuits. Agarwal et al.~\cite{ste} achieved polylogarithmic update complexity from structured encryption in the semi-honest model, and Alborch et al.~\cite{circuit} combined Circuit-PSI with shuffling to conceal intermediate intersections. Most recently, Liu et al.~\cite{symmetric} (FastUPSI) replaced item-linear public-key operations with symmetric-key affine set encodings, providing both a Path-ORAM construction (\code{tree}, non-adaptive)~\cite{pathoram} and an adaptive Cuckoo construction (\code{cuckoo}) supporting deletions under semi-honest security. These UPSI constructions target semi-honest update efficiency and omit committed-set consistency and public auditability.

\emph{Committed, authorized, and publicly verifiable PSI} strengthens accountability. Authorized PSI~\cite{ct10,falzon25} validates client items via a certifying authority. Jiang, Wei, and Pan~\cite{jwp22} introduced publicly verifiable PSI from homomorphic encryption for static single-shot intersections. Goel et al.~\cite{pics} introduced PICS, combining VOLE-PSI~\cite{rs21,rr22} with reusable set commitments to enforce strong receiver consistency and weak sender consistency (preventing sender injection while permitting subset evaluation). Updating a set in PICS requires recommitting and re-executing the full protocol, and verification stays private between the participants.

\crd{} specifically addresses \emph{dynamic bilateral updates with full input consistency and public auditing}: it supports simultaneous additions and deletions with $O(\sqrt{N})$ state accesses, binds both parties to their exact post-edit sets across epochs, and enables independent third-party verification. Table~\ref{tab:positioning} contrasts published protocols across security model, adaptive updates, bilateral substitutions, strong sender consistency, public auditing, and update communication. For zero-knowledge proofs, \crd{} combines sum-check folding~\cite{lfkn} and discrete-log inner-product techniques~\cite{bootle16,bulletproofs} with Reed--Solomon code sampling from transparent sublinear arguments~\cite{ligero}, achieving straight-line knowledge extraction in the programmable random-oracle model~\cite{fs,br,afkr,rt}.

\begin{table*}[t]
\centering\footnotesize
\setlength{\tabcolsep}{3pt}
\caption{Functional and security comparison of representative published PSI protocols. ``Adaptive Updates'' denotes adaptive input selection across epochs under static corruption (not adaptive party corruption). For \crd{}, bilateral updates are fixed-size cardinality-preserving substitutions ($m/2$ deletions and $m/2$ insertions per party), update communication is $O((s+m)\sqrt{N})$, and full computation is analyzed in Section~\ref{sec:window}. $^\dagger$PV-PSI~\cite{jwp22} targets static single-shot computation integrity and uses a separate security interface from reusable committed-set input consistency.}
\label{tab:positioning}
\begin{tabular*}{\linewidth}{@{\extracolsep{\fill}}llcccccc@{}}
\toprule
Protocol & Venue & Security & Adaptive & Bilateral & Strong Sender & Public & Update \\
 & & Model & Updates & Del./Ins. & Consistency & Audit & Comm. \\
\midrule
RR22 / VOLE-PSI~\cite{rs21,rr22} & EC'21 / CCS'22 & Malicious & --- & \no & \no & \no & $O(|X|+|Y|)$ \\
PV-PSI~\cite{jwp22} & SocialSec'22 & Malicious & --- & \no & \yes$^\dagger$ & \yes & $O(|X|+|Y|)$ \\
BMSTZ24~\cite{revisit} & ASIACRYPT'24 & Semi-honest & \no & \yes & \no & \no & $\tilde{O}(m)$ \\
STE-UPSI~\cite{ste} & CiC'26 & Semi-honest & \no & \yes & \no & \no & $\tilde{O}(m)$ \\
Circuit-UPSI~\cite{circuit} & ACNS'26 & Semi-honest & \no & \yes & \no & \no & $\tilde{O}(m)$ \\
FastUPSI-tree~\cite{symmetric} & EUROCRYPT'26 & Semi-honest & \no & \yes & \no & \no & $\tilde{O}(m)$ \\
FastUPSI-cuckoo~\cite{symmetric} & EUROCRYPT'26 & Semi-honest & \yes & \yes & \no & \no & $\tilde{O}(m)$ \\
PICS~\cite{pics} & USENIX Sec.'26 & Malicious & \yes & \no & \no\ (subset) & \no & $O(|X|+|Y|)$ \\
\textbf{\crd{} (Ours)} & --- & \textbf{Malicious} & \yes & \yes\ (fixed) & \yes & \yes & $O((s+m)\sqrt{N})$ \\
\bottomrule
\end{tabular*}
\end{table*}

\subsection{Formal Security Definitions and Public Auditability}\label{sec:func}
Let $\U=\{0,\ldots,N-1\}$ be a public address universe with $N=n^2$ ($n$ a power of two), $w\in\{1,\ldots,N-1\}$ the fixed public set weight, $m$ an even public batch size, and $s$ the refresh stride satisfying
\[
 m\equiv 0\pmod 2,\quad m\mid n,\quad s\mid n,\quad \tfrac{m}{2}\le \min(w,\,N-w).
\]
These constraints ensure that both parties can always perform $m/2$ deletions and $m/2$ insertions while partitioning row blinds and rolling refreshes evenly across the $n$ rows. Following standard simulation-based definitions for reactive two-party computation~\cite{goldreich04}, we formalize the ideal functionality and three explicit audit and security properties.

\begin{definition}[Stateful Bilateral-Update PSI Functionality $\mathcal{F}_{\mathrm{buPSI}}$]\label{def:func}
$\mathcal{F}_{\mathrm{buPSI}}$ interacts with parties $\A,\B$, an adversary $\mathcal{A}$ statically corrupting at most one party $i\in\{0,1\}$ (or observing publicly when $i=\mathrm{pub}$), and an environment $\mathcal{Z}$ that may choose future edits adaptively between completed epochs. The functionality maintains committed sets $(X^{(t)},Y^{(t)})$, an internal status flag $\mathsf{active}\in\{\top,\bot\}$, and a certified epoch counter $t_{\rm pub}$:
\begin{enumerate}
\item \textbf{Registration ($t=0$).} Each $P_b$ supplies $S_b^{(0)}\subseteq\U$ with $|S_b^{(0)}|=w$. If either input is invalid or $\mathcal{A}$ sends $\mathsf{abort}$, set $\mathsf{active}\leftarrow\bot$ and terminate permanently. Otherwise set $(X^{(0)},Y^{(0)})\leftarrow(S_0^{(0)},S_1^{(0)})$. If $i=1$, release $J^{(0)}=X^{(0)}\cap Y^{(0)}$ to $\mathcal{A}$ immediately prior to the final registration round (Round~5); if $\mathcal{A}$ does not abort, deliver $J^{(0)}$ to honest $\B$ and set $t_{\rm pub}\leftarrow 0$.
\item \textbf{Bilateral Substitution ($t\ge 1$).} While $\mathsf{active}=\top$, each $P_b$ submits $(\Del_b^{(t)},\Ins_b^{(t)})$ satisfying
\begin{equation}
\begin{aligned}
 \Del_b^{(t)}&\subseteq S_b^{(t-1)},&\quad \Ins_b^{(t)}&\subseteq\U\setminus S_b^{(t-1)},\\
 |\Del_b^{(t)}|&=|\Ins_b^{(t)}|=m/2,&&
\end{aligned}
 \label{eq:legalset}
\end{equation}
with distinct addresses inside each party's batch (overlap across parties is unrestricted). Set $S_b^{(t)}=(S_b^{(t-1)}\setminus\Del_b^{(t)})\cup\Ins_b^{(t)}$ and $J^{(t)}=X^{(t)}\cap Y^{(t)}$.
\item \textbf{Delivery, Public Finalization, and Abort.} Three distinct events govern epoch $t$:
  (a)~\emph{Output release (Round~7)}: if $i=1$, $\mathcal{F}_{\mathrm{buPSI}}$ delivers $J^{(t)}$ to $\mathcal{A}$ immediately before $\A$'s Round~7 message.
  (b)~\emph{Public finalization (Round~8)}: once both parties complete Round~8 (the public receipt), $\mathcal{F}_{\mathrm{buPSI}}$ installs $(X^{(t)},Y^{(t)})$ as the active state, delivers $J^{(t)}$ to honest $\B$, and increments $t_{\rm pub}\leftarrow t$.
  (c)~\emph{Permanent termination}: any abort or invalid message sets $\mathsf{active}\leftarrow\bot$ and permanently halts the session, leaving $t_{\rm pub}$ as the final certified epoch.
\end{enumerate}
\end{definition}

\begin{definition}[Public Audit Completeness]\label{def:aud_comp}
Let $\Pi=(\mathsf{Setup},\mathsf{Run},\mathsf{Verify})$ denote a bilateral-update PSI protocol executed over an authenticated, ordered channel producing a public transcript $\tau$ and authenticated history anchors $(h_0,h_t)$ (the SHA-384 digests of registration Round~5 and epoch-$t$ Round~8). Protocol $\Pi$ satisfies \emph{public audit completeness} if, for every valid sequence of registration sets $(X^{(0)},Y^{(0)})$ and legal bilateral edits $\{(\Del_b^{(t)},\Ins_b^{(t)})\}_{t=1}^{\mathcal{R}}$ satisfying~\eqref{eq:legalset}, an honest execution of the idealized protocol (with unbounded nonzero rejection sampling and exact equation checks) producing transcript $\tau$ and anchors $(h_0,h_{\mathcal{R}})$ satisfies $\mathsf{Verify}(\mathsf{pp},\tau,\mathcal{R},h_0,h_{\mathcal{R}})=1$ with probability $1$. (Section~\ref{sec:impl} and Appendix~\ref{app:stat} bound the negligible statistical deviation introduced by finite sampling caps in the concrete implementation.)
\end{definition}

\begin{definition}[Public Audit Soundness]\label{def:aud_sound}
Protocol $\Pi$ satisfies \emph{$\epsilon_{\mathrm{aud}}$-public audit soundness} (public verification of committed state transitions and intersection correctness under one static corruption) if there exists a PPT proof-level online straight-line extractor $\mathcal{E}$—taking solely transcript prefixes $\tau_{\le r}$ and the adversary's pre-draw random-oracle query prefix $\mathcal{Q}_{\mathcal{A}}^{<\mathrm{draw}}$, whereas the public verifier $\mathsf{Verify}$ inspects only $(\mathsf{pp},\tau,t,h_0,h_t)$—such that for every PPT adversary $\mathcal{A}$ corrupting $P_i$ ($i\in\{0,1\}$) and interacting with honest $P_{1-i}$ holding private input sequence $\{S_{1-i}^{(r)}\}_{r=0}^t$, whenever $\mathsf{Verify}(\mathsf{pp},\tau,t,h_0,h_t)=1$ on the session's authenticated anchors $(h_0,h_t)$:
(1)~$\mathcal{E}$ recovers a computationally binding state history $\{S_i^{(r)}\}_{r=0}^t$ for the corrupted party whose initial weight equals $w$ and whose consecutive transitions satisfy~\eqref{eq:legalset} (combining with the experiment's honest inputs $\{S_{1-i}^{(r)}\}_{r=0}^t$, bound to $P_{1-i}$'s commitments by completeness, to determine $\{(X^{(r)},Y^{(r)})\}_{r=0}^t$);
(2)~honest $\B$'s delivered outputs equal $X^{(r)}\cap Y^{(r)}$ for all $0\le r\le t$; and
(3)~two distinct accepted transcripts or extracted corrupted state histories share $(h_0,h_t)$ with probability at most $\epsilon_{\mathrm{aud}}$.
Public audit soundness certifies cryptographic adherence to the committed sets and legal substitution rules under one static corruption, whereas external institutional processes govern the provenance and authorization of initial records.
\end{definition}

\begin{definition}[Active Security and Public Transcript Privacy]\label{def:active}
Protocol $\Pi$ realizes $\mathcal{F}_{\mathrm{buPSI}}$ with advantage $\epsilon_i$ for corruption profile $i\in\{0,1,\mathrm{pub}\}$ if there exists a PPT straight-line simulator $\mathcal{S}_i$ such that for every PPT environment $\mathcal{Z}$ and adversary $\mathcal{A}$,
\[
 \left|\Pr\bigl[\mathsf{Real}_{\Pi,\mathcal{A},\mathcal{Z}}(i)=1\bigr]
      -\Pr\bigl[\mathsf{Ideal}_{\mathcal{F}_{\mathrm{buPSI}},\mathcal{S}_i,\mathcal{Z}}(i)=1\bigr]\right|
 \le \epsilon_i .
\]
The case $i=\mathrm{pub}$ formalizes \emph{public transcript privacy}: given only public parameters, roles, frame lengths, and the stopping point $(t_{\rm stop},r_{\rm stop})$ (stopping epoch and stopping round, covering completed certified epochs $r_{\rm stop}=8$, unfinalized partial epochs $r_{\rm stop}<8$, and registration aborts $t_{\rm stop}=0$), $\mathcal{S}_{\mathrm{pub}}$ simulates the entire public transcript prefix up to $(t_{\rm stop},r_{\rm stop})$ from public parameters alone.
\end{definition}

\subsection{Disjoint Output Decomposition}\label{sec:split}
Let $Y^- = Y\setminus\Del_1$ denote the retained receiver set, write $S[u]\in\{0,1\}$ for membership, and let $\triangle$ denote symmetric difference. Define
\begin{equation}
 H_{\rm hit}=Y^-\cap(\Del_0\cup\Ins_0),\qquad
 J'=\big((J\setminus\Del_1)\triangle H_{\rm hit}\big)
        \sqcup\big(X'\cap\Ins_1\big).
 \label{eq:partition}
\end{equation}

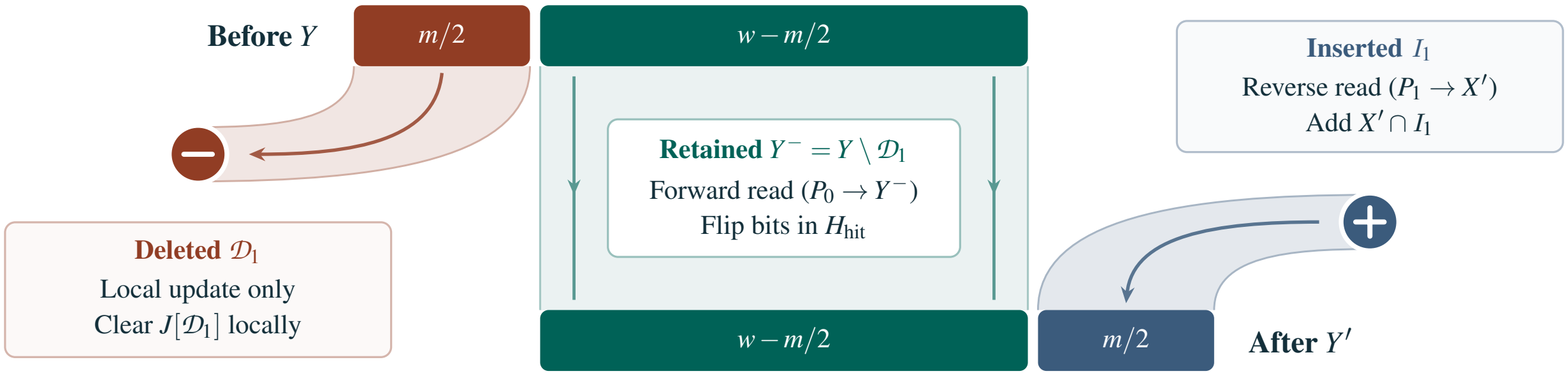
\begin{figure*}[t]
\centering
\begin{tikzpicture}[x=1pt,y=-1pt,inner sep=0pt,font=\footnotesize,text=ink,>=Stealth]
  \tikzset{
    sizelbl/.style={text=white,font=\footnotesize\bfseries},
    setlbl/.style={font=\small\bfseries,text=ink},
    card/.style={rounded corners=3pt,fill=white,line width=0.6pt,align=center,
                 inner xsep=8pt,inner ysep=5pt},
    chead/.style={font=\footnotesize\bfseries}
  }
  \path[use as bounding box] (0,-2) rectangle (470,114);

  \fill[pine!8] (163,20) rectangle (307,92);
  \draw[pine!35,line width=0.6pt] (163,20) -- (163,92) (307,20) -- (307,92);
  \foreach \x in {173,297}{
    \draw[pine!65,line width=0.9pt,-{Stealth[length=4.5pt,width=3.8pt]}]
      (\x,23) -- (\x,58);
    \draw[pine!65,line width=0.9pt] (\x,56) -- (\x,89);
  }

  \fill[rust!13]
    (108,20) .. controls (108,36) and (86,38) .. (62,38)
    -- (62,54) .. controls (118,54) and (160,47) .. (160,20) -- cycle;
  \draw[rust!42,line width=0.55pt]
    (108,20) .. controls (108,36) and (86,38) .. (62,38)
    (160,20) .. controls (160,47) and (118,54) .. (62,54);
  \draw[rust!85,line width=1.0pt,-{Stealth[length=4.8pt,width=4pt]}]
    (134,22) .. controls (132,42) and (108,46) .. (77,46);

  \fill[slate!14]
    (362,92) .. controls (362,76) and (384,74) .. (408,74)
    -- (408,58) .. controls (352,58) and (310,65) .. (310,92) -- cycle;
  \draw[slate!45,line width=0.55pt]
    (362,92) .. controls (362,76) and (384,74) .. (408,74)
    (310,92) .. controls (310,65) and (352,58) .. (408,58);
  \draw[slate!85,line width=1.0pt,-{Stealth[length=4.8pt,width=4pt]}]
    (393,66) .. controls (362,66) and (338,70) .. (336,90);

  \fill[rust,rounded corners=2.5pt]  (108,2) rectangle (160,20);
  \fill[pine,rounded corners=2.5pt]  (163,2) rectangle (307,20);
  \fill[pine,rounded corners=2.5pt]  (163,92) rectangle (307,110);
  \fill[slate,rounded corners=2.5pt] (310,92) rectangle (362,110);

  \node[sizelbl] at (134,11) {$m/2$};
  \node[sizelbl] at (235,11) {$w-m/2$};
  \node[sizelbl] at (235,101) {$w-m/2$};
  \node[sizelbl] at (336,101) {$m/2$};

  \node[setlbl,anchor=east] at (98,11) {Before $Y$};
  \node[setlbl,anchor=west] at (372,101) {After $Y'$};

  \fill[rust,draw=white,line width=1.4pt]  (62,46) circle (8.5);
  \draw[white,line width=1.5pt,line cap=round] (57.8,46) -- (66.2,46);

  \fill[slate,draw=white,line width=1.4pt] (408,66) circle (8.5);
  \draw[white,line width=1.5pt,line cap=round] (403.8,66) -- (412.2,66) (408,61.8) -- (408,70.2);

  \node[card,draw=rust!38,fill=rust!3,minimum width=114pt] at (62,86) {%
    {\color{rust}\textbf{Deleted $\Del_1$}}\\[2pt]
    Local update only\\[1pt]
    Clear $J[\Del_1]$ locally};

  \node[card,draw=pine!40,fill=white,minimum width=104pt] at (235,56) {%
    {\color{pine}\textbf{Retained $Y^-=Y\setminus\Del_1$}}\\[2.5pt]
    Forward read ($\A\to Y^-$)\\[1pt]
    Flip bits in $H_{\rm hit}$};

  \node[card,draw=slate!40,fill=slate!3,minimum width=114pt] at (408,26) {%
    {\color{slate}\textbf{Inserted $\Ins_1$}}\\[2pt]
    Reverse read ($\B\to X'$)\\[1pt]
    Add $X'\cap\Ins_1$};
\end{tikzpicture}
\caption{Disjoint decomposition of a bilateral update $Y\to Y'=Y^-\sqcup\Ins_1$ (not to scale).}
\label{fig:split}
\end{figure*}

\begin{lemma}[Disjoint Output Recovery]\label{lem:split}
Equation~\eqref{eq:partition} holds for every legal simultaneous bilateral update. Given $Y^-$ and two consecutive intersections $(J,J')$, the receiver $\B$ uniquely reconstructs the unordered forward hit set as $H_{\rm hit}=Y^-\cap(J\triangle J')$.
\end{lemma}
\begin{proof}
Every address in $\Del_1$ lies outside $Y'$ and is cleared from $J$. On the retained subset $Y^-$, membership in $X\cap Y^-$ flips if and only if $\A$ toggles its bit at that address, i.e., $u\in\Del_0\cup\Ins_0$. Every newly inserted address in $\Ins_1$ is disjoint from $Y^-$ and enters $J'$ if and only if $u\in X'$. Outside $Y^-\cup\Ins_1$, $Y'$ is empty. Restricting $J\triangle J'$ to $Y^-$ cancels all changes on $\Del_1\cup\Ins_1$ and isolates $H_{\rm hit}$, yielding the disjoint three-way decomposition illustrated in Figure~\ref{fig:split} that resolves every modified coordinate in a single direction and prevents cross-direction leakage on overlapping edits.
\end{proof}

\section{Private Reads over a Rolling Snapshot}\label{sec:read}

\subsection{Committed State, Registration, and Scheduled Refresh}\label{sec:state}
We work in a prime-order additive group $\GG$ of order $p$ with generator $G$ and scalar field $\F$ satisfying $p>\max(N,9)$ together with $D_c=2^d\mid(p-1)$ and $k\le D_c$ for every Reed--Solomon encoding domain $(d,k)$ of Section~\ref{sec:encoding} (ensuring a primitive $D_c$-th root of unity $\omega\in\F$ with distinct evaluation points $\{\omega^i\}_{i<D_c}$ and distinct interpolation nodes $\{0,\ldots,9\}\subset\F$). Let $[P]\in\{0,1\}$ denote the indicator of predicate $P$, and write $\ip{a}{H}=\sum_{i=0}^{n-1} a_iH_i$. Address $kn+i$ ($0\le k,i<n$) carries nonzero label $q=1+kn+i$. The public points $H_i$, $T_k$, $H_*$, $J_b$, and vector-commitment bases are independently sampled nonzero generators derived via domain-separated hashing.

Each party represents its current set as an $n\times n$ binary matrix $M$ and maintains row-wise Pedersen commitments $C_k$ together with an encrypted rolling snapshot $\bar M$ consisting of anchor commitments $\bar C_k$, row public keys $K_k$, and ElGamal-masked cells $D_{ki}$:
\begin{equation}
 C_k=r_kG+\sum_{i=0}^{n-1} M_{ki}H_i,\quad
 K_k=v_kG,\quad
 D_{ki}=v_kH_i+\bar M_{ki}G .
 \label{eq:state}
\end{equation}
The owner retains row keys $v_k$ and row blinds $r_k,\bar r_k$. Superscripts $0$ and $1$ distinguish $\A$ and $\B$ when required. All honest row, query, answer, and authentication keys are fresh nonzero scalars; all blinds are uniform in $\F$.

\lead{Registration}
At registration, $\bar M=M$ and $\bar C=C$. Both parties publish row commitments proving binary entries and exact weight $w$, then publish encrypted snapshots and receiver authentication tags (Section~\ref{sec:bind}). To deliver the initial intersection $J=X\cap Y$, $\A$ samples fresh ephemeral scalars $s_{ki}\in\F$ and sends encrypted products over $\B$'s snapshot:
\begin{equation}
 L_{ki}=s_{ki}G+X_{ki}H_i,\qquad
 B^{\rm reg}_{ki}=s_{ki}K^1_k+X_{ki}D^1_{ki}.
 \label{eq:reg}
\end{equation}
The receiver decrypts each cell via $B^{\rm reg}_{ki}-v^1_kL_{ki}=X_{ki}Y_{ki}G$. A proof binds $(L_{ki},B^{\rm reg}_{ki})$ to $\A$'s committed table $X$. Both parties cache their peer's encrypted snapshot locally for subsequent updates.

\lead{Scheduled Rolling Refresh}
At update $t\ge 1$, each party refreshes $s$ consecutive rows of its \emph{previously installed} state, beginning at row $s((t-1)\bmod(n/s))$ (with $s\mid n$). Refreshing publishes fresh row keys and ciphertexts, updates the anchors $\bar C_k$, and clears the local difference logs of those rows. Because the schedule is deterministic and public, it discloses zero information about edit locations. Each party tracks the sparse set of positions where $M$ differs from $\bar M$, removing an entry whenever a second flip restores its snapshot bit. Because every row refreshes once per $n/s$ updates, each per-party difference log holds at most
\begin{equation}
    L_{\max}=m n/s
    \label{eq:log}
\end{equation}
entries immediately after editing. In the reverse direction, $\A$ answers over $X'$; in the forward direction, $\B$ answers over $Y^-$ and applies $\Ins_1$ to its difference log after generating the forward reply.

\subsection{Masked Column Queries and Bilateral Private Reads}\label{sec:query}
To privately read column $i_j$ associated with committed edit slot $j$ at address $(k_j,i_j)$, the requester samples fresh $a_j\in\F$ and nonzero $x_j\in\F$, and publishes a masked one-hot query:
\begin{equation}
 U_j=H_{i_j}+a_jG,\qquad Q_j=x_jG,\qquad
 A_{ji}=x_jH_i+[i=i_j]G .
 \label{eq:query}
\end{equation}
Given $\Delta_{ki}=M_{ki}-\bar M_{ki}\in\{-1,0,1\}$, the answerer chooses fresh nonzero $y_j\in\F$, publishes $Y_j^*=y_jG$, and returns one point per row:
\begin{equation}
 B_{jk}=(r_k-\bar r_k)Q_j+\sum_{i:\,\Delta_{ki}\ne 0}\Delta_{ki} A_{ji}
                          -v_k U_j+y_j T_k .
 \label{eq:answer}
\end{equation}
Evaluating~\eqref{eq:answer} visits only the sparse difference positions stored in the local log, keeping the queried column hidden from the answerer.

\begin{lemma}[Private Read Identity]\label{lem:read}
For every well-formed query $(U_j,Q_j,A_j)$ targeting column $i_j$ and every row $k\in\{0,\ldots,n-1\}$,
\begin{equation}
 D_{k i_j}+B_{jk}+a_jK_k-x_j(C_k-\bar C_k)
       = M_{k i_j}G+y_jT_k .
 \label{eq:read}
\end{equation}
\end{lemma}
\begin{proof}
Expanding the left-hand side via~\eqref{eq:state}, \eqref{eq:query}, and~\eqref{eq:answer}, $a_jK_k$ cancels $-a_jv_kG$ inside $-v_kU_j$, while $-v_kH_{i_j}$ cancels $v_kH_{i_j}$ in $D_{ki_j}$. The terms proportional to $x_j$ equal $x_j\bigl((r_k-\bar r_k)G+\sum_i\Delta_{ki}H_i\bigr)=x_j(C_k-\bar C_k)$ and cancel upon subtraction. The remaining terms equal $\bar M_{ki_j}G+\Delta_{ki_j}G+y_jT_k=M_{ki_j}G+y_jT_k$.
\end{proof}

\lead{Reverse Private Read ($\Ins_1$ against $X'$)}
The receiver queries only its $m/2$ inserted addresses. For each insertion $(k_j,i_j)$, $\B$ forms $V_j=T_{k_j}+t_jG$ with fresh $t_j\in\F$ and proves that $k_j$ matches its committed edit. The sender returns $L_j=y_jV_j$ with a shared-exponent proof relative to $Y_j^*$. Adding $t_jY_j^*-L_j$ to the left-hand side of~\eqref{eq:read} at $k_j$ cancels $y_jT_{k_j}$ and recovers $X'[k_jn+i_j]G$. All other rows remain masked by $y_jT_k$.

\lead{Forward Private Read ($\Del_0\cup\Ins_0$ against $Y^-$)}
The sender queries all $m$ edits in a fresh uniform permutation, and $\B$ answers on $Y^-$. To keep receiver memberships concealed from $\A$ while allowing $\B$ to identify toggle addresses, $\A$ publishes for each slot $j$ (with $k=k_j$, $i=i_j$, $q=q_j$):
\begin{align}
 V_j&=qT_k+t_jG,\quad P_j=qD_{ki}+u_jG,\nonumber\\
 R_j&=u_jH_*+w_jG,\label{eq:p}\\
 O_j&=q\big(D_{ki}+B_{jk}+a_jK_k-x_j(C_k-\bar C_k)\big)+t_jY_j^* .
 \label{eq:out}
\end{align}
The receiver computes $O_j-y_jV_j=qY^-[kn+i]G$. Whenever $Y^-[kn+i]=0$, the result is the group identity, concealing the sender's edit address. Whenever $Y^-[kn+i]=1$, $\B$ recovers $q\in\{1,\ldots,N\}$ via baby-step giant-step over a cached $n$-entry table of multiples of $G$ in $O(mn)$ group operations, obtaining the exact bit to flip in~\eqref{eq:partition}.

\section{Authenticating Hidden Selections and Verifiable Receipts}\label{sec:bind}

\subsection{Hidden-Cell Authentication and Public Receipts}\label{sec:receipt}
Public relations verify the linear consistency of $O_j-P_j$ using $\A$'s committed edit and $\B$'s public replies, while leaving $P_j$ unbound to the actual cached ciphertext $D_{k_ji_j}$. An adversarial sender could otherwise substitute an arbitrary point for $D_{k_ji_j}$ in~\eqref{eq:p}--\eqref{eq:out} and silently suppress a match.

To authenticate hidden cell selections at $O(\sqrt{N})$ cost, $\B$ samples long-term nonzero authentication keys $\alpha,\gamma\in\F$ once at registration and fresh row tag keys $z_k\in\F$ for every snapshot version of row $k$, publishing
\begin{equation}
\begin{aligned}
 W&=\alpha G+\gamma H_*,&\quad \Gamma&=\gamma G,\\
 Z_k&=z_kG,&\quad E_{ki}&=\alpha D_{ki}+z_kH_i .
\end{aligned}
 \label{eq:tag}
\end{equation}
The receiver proves tag validity at registration and on every refresh while keeping $(W,\Gamma)$ fixed. The sender caches $(D_{ki},E_{ki})$ locally and accesses only the $m$ selected cells per update.

Let $d_{jk}=[k=k_j]$ and $F_{jk}=q_jd_{jk}$. Once $(V,O,P,R)$ are fixed in the transcript, a fresh Fiat--Shamir challenge $\lambda\in\F$ defines weights $\lambda_j=\lambda^j$. Using row blinds $b_k$ already committed in its edit proof, $\A$ computes and sends $A_k^*$ ($0\le k<n$) and a single aggregated tag $\Theta$:
\begin{align}
 A_k^*&=b_kG+\sum_{j=0}^{m-1}\lambda_j F_{jk}U_j,\qquad
 \widetilde b_k=b_k+\sum_{j=0}^{m-1}\lambda_j F_{jk}a_j,\label{eq:astar}\\
 \Theta&=\sum_{j=0}^{m-1}\lambda_j(q_j E_{k_j i_j}+u_jW+w_j\Gamma)
                         +\sum_{k=0}^{n-1}\widetilde b_kZ_k .\label{eq:theta}
\end{align}
Setting $P=\sum_j\lambda_j P_j$ and $R=\sum_j\lambda_j R_j$, the receiver checks the single group equation
\begin{equation}
 \Theta=\alpha P+\gamma R+\sum_{k=0}^{n-1} z_k A_k^* .
 \label{eq:receipt}
\end{equation}
Expanding~\eqref{eq:tag}--\eqref{eq:theta} confirms that~\eqref{eq:receipt} holds identically whenever every $P_j$ incorporates the genuine ciphertext $D_{k_ji_j}$. Upon verification, $\B$ publishes a zero-knowledge receipt proving~\eqref{eq:receipt} under the exact exponents committed in $(W,\Gamma,\{Z_k\})$, allowing any public verifier to validate the hidden selections while keeping all accessed addresses private.

\subsection{Message Ordering and State Delivery}\label{sec:order}
Every transmitted frame carries a version tag, epoch counter, round identifier, sender role, predecessor SHA-384 history digest, and a Schnorr signature~\cite{schnorr}. Each proof context absorbs the peer's latest signature nonce point, and consecutive same-sender frames (registration Rounds~3--4 and update Rounds~5--6) additionally absorb the raw signed bytes of the immediately preceding frame so the simulator can reconstruct chained proof prefixes deterministically.

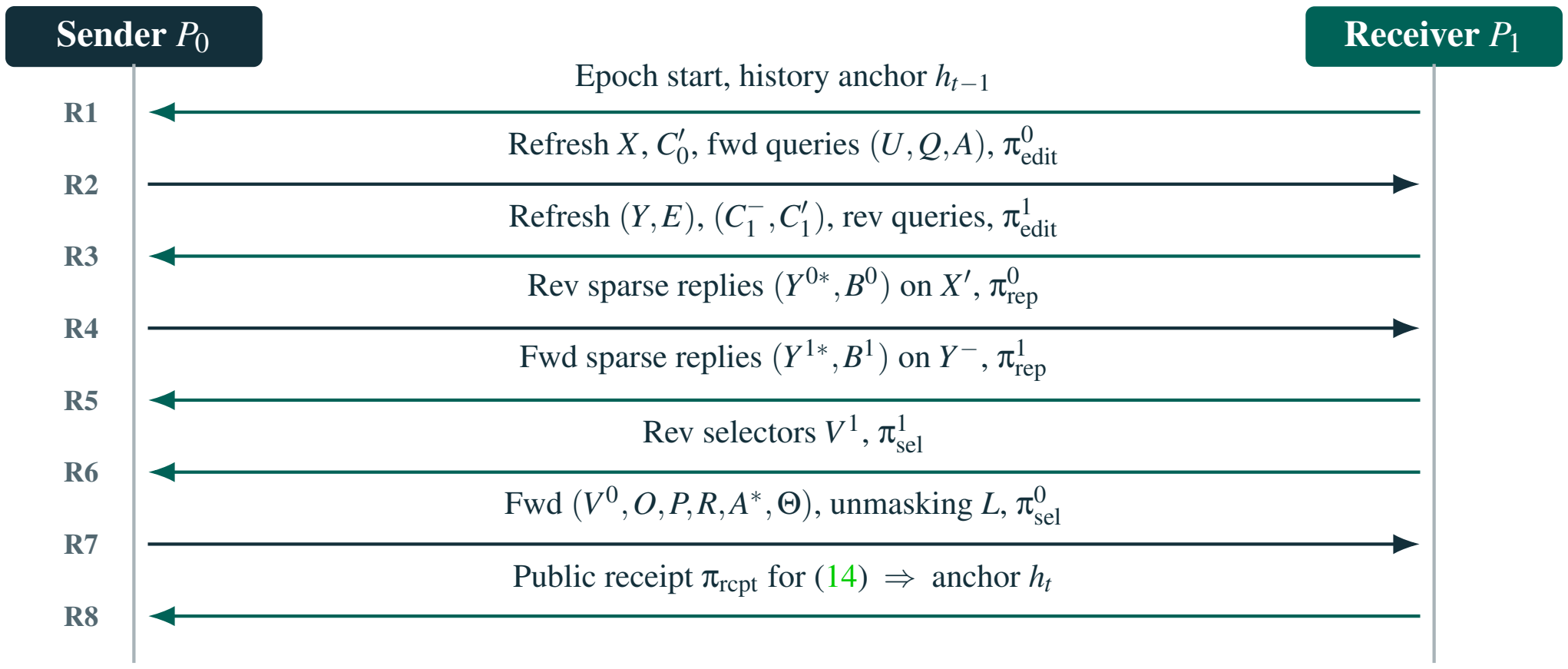
\begin{figure*}[t]
\centering
\begin{tikzpicture}[x=1cm,y=0.62cm,font=\footnotesize,>=Latex]
\def\xl{0}
\def\xr{11.2}
\node[draw=ink,fill=ink,text=white,rounded corners=2pt,minimum width=2.2cm,minimum height=0.50cm,font=\small\bfseries] (p0) at (\xl,0) {Sender $\A$};
\node[draw=pine,fill=pine,text=white,rounded corners=2pt,minimum width=2.2cm,minimum height=0.50cm,font=\small\bfseries] (p1) at (\xr,0) {Receiver $\B$};
\draw[thick,draw=soft!50] (\xl,-0.38) -- (\xl,-8.70);
\draw[thick,draw=soft!50] (\xr,-0.38) -- (\xr,-8.70);

\node[anchor=east,font=\scriptsize\bfseries\color{soft}] at (\xl-0.18,-1.05) {R1};
\draw[<-,thick,draw=pine] (\xl+0.12,-1.05) -- (\xr-0.12,-1.05) node[midway,above=1pt,text=ink] {Epoch start, history anchor $h_{t-1}$};

\node[anchor=east,font=\scriptsize\bfseries\color{soft}] at (\xl-0.18,-2.05) {R2};
\draw[->,thick,draw=ink]  (\xl+0.12,-2.05) -- (\xr-0.12,-2.05) node[midway,above=1pt,text=ink] {Refresh $X$, $C_0'$, fwd queries $(U,Q,A)$, $\pi_{\rm edit}^0$};

\node[anchor=east,font=\scriptsize\bfseries\color{soft}] at (\xl-0.18,-3.05) {R3};
\draw[<-,thick,draw=pine] (\xl+0.12,-3.05) -- (\xr-0.12,-3.05) node[midway,above=1pt,text=ink] {Refresh $(Y,E)$, $(C_1^-,C_1')$, rev queries, $\pi_{\rm edit}^1$};

\node[anchor=east,font=\scriptsize\bfseries\color{soft}] at (\xl-0.18,-4.05) {R4};
\draw[->,thick,draw=ink]  (\xl+0.12,-4.05) -- (\xr-0.12,-4.05) node[midway,above=1pt,text=ink] {Rev sparse replies $(Y^{0*},B^0)$ on $X'$, $\pi_{\rm rep}^0$};

\node[anchor=east,font=\scriptsize\bfseries\color{soft}] at (\xl-0.18,-5.05) {R5};
\draw[<-,thick,draw=pine] (\xl+0.12,-5.05) -- (\xr-0.12,-5.05) node[midway,above=1pt,text=ink] {Fwd sparse replies $(Y^{1*},B^1)$ on $Y^-$, $\pi_{\rm rep}^1$};

\node[anchor=east,font=\scriptsize\bfseries\color{soft}] at (\xl-0.18,-6.05) {R6};
\draw[<-,thick,draw=pine] (\xl+0.12,-6.05) -- (\xr-0.12,-6.05) node[midway,above=1pt,text=ink] {Rev selectors $V^1$, $\pi_{\rm sel}^1$};

\node[anchor=east,font=\scriptsize\bfseries\color{soft}] at (\xl-0.18,-7.05) {R7};
\draw[->,thick,draw=ink]  (\xl+0.12,-7.05) -- (\xr-0.12,-7.05) node[midway,above=1pt,text=ink] {Fwd $(V^0,O,P,R,A^*,\Theta)$, unmasking $L$, $\pi_{\rm sel}^0$};

\node[anchor=east,font=\scriptsize\bfseries\color{soft}] at (\xl-0.18,-8.05) {R8};
\draw[<-,thick,draw=pine] (\xl+0.12,-8.05) -- (\xr-0.12,-8.05) node[midway,above=1pt,text=ink] {Public receipt $\pi_{\rm rcpt}$ for~\eqref{eq:receipt} $\;\Rightarrow\;$ anchor $h_t$};
\end{tikzpicture}
\caption{Eight-round message flow for one \crd{} bilateral update (Rounds R1--R8). Registration executes five rounds (session start, initial commitments, receiver snapshot/tags, and sender snapshot/products~\eqref{eq:reg}).}
\label{fig:schedule}
\end{figure*}

Figure~\ref{fig:schedule} summarizes the eight-round update interaction. Registration executes five rounds: $\B$ opens the session (Round~1), both parties commit to their initial tables (Rounds~2--3), $\B$ encrypts and tags $Y$ (Round~4), and $\A$ encrypts $X$ and delivers the initial products~\eqref{eq:reg} (Round~5). On updates, an honest receiver verifies all of Round~7—including~\eqref{eq:receipt} and reverse unmasking—emits its Round~8 receipt, and installs $J'$. A transcript missing Round~8 fails to advance any public verifier to the next certified epoch.

\subsection{Proved Algebraic Relations}\label{sec:relations}
Each frame carries zero-knowledge proofs binding transmitted group elements to the committed history. Independent Fiat--Shamir challenges aggregate separate relation families, while disjoint powers of one challenge aggregate individual gates within a family.

\lead{Table Initialization and Edit Legality}
Registration proofs enforce $M_{ki}(M_{ki}-1)=0$ and $\sum_{k,i} M_{ki}=w$. During an update, each party commits per edit slot $j\in\{0,\ldots,m-1\}$ to a one-hot column vector $h_j$, a one-hot row vector $d_j$, an edit sign $\sigma_j\in\{-1,+1\}$, and the pre-edit row $m_j$ with blind $\rho_j$. Quadratic gates enforce binary entries, unit sums, and
\begin{align}
 q_j&=1+\sum_{i=0}^{n-1} i h_{ji}+n\sum_{k=0}^{n-1} k d_{jk},\nonumber\\
 \sum_{k=0}^{n-1} d_{jk} C^{\rm old}_k
     &=\rho_jG+\sum_{i=0}^{n-1} m_{ji}H_i,\label{eq:prior}\\
 \sigma_j^2&=1,\qquad
 2\ip{h_j}{m_j}+\sigma_j=1 .\label{eq:legal}
\end{align}
Pairwise distinctness across the $m$ addresses is enforced by inverse witnesses satisfying $(q_j-q_l)\eta_{jl}=1$ for all $j\ne l$. The sender proves $\sum_j\sigma_j=0$, while the receiver fixes $\sigma_j=-1$ on the first $m/2$ slots ($\Del_1$) and $\sigma_j=+1$ on the remaining $m/2$ slots ($\Ins_1$). Writing $S_{jk}=\sigma_j d_{jk}$, each state transition segment $\mathcal{B}$ (one segment for $\A$, two segments joined at $Y^-$ for $\B$) satisfies
\begin{equation}
 C^{\rm after}_k-C^{\rm before}_k
       =\ell_kG+\sum_{j\in\mathcal B} S_{jk}U_j ,
 \label{eq:transition}
\end{equation}
allowing an extractor to update every row blind across edits, including rows modified multiple times within one batch.

\lead{Linking Edit Witnesses to Private Selections}
To bind edit witnesses (Rounds~2--3) to selection proofs (Rounds~6--7), each edit row also includes $F_j$, $x_jF_j$, $a_jF_j$, and selection randomness verified by quadratic gates, together with a fresh commitment to a compact projected row: $(F_j,x_jF_j,a_jF_j,t_j,u_j,w_j,b_{(n/m)j},\ldots,b_{(n/m)(j+1)-1})$ for $\A$ (where $m\mid n$) and $(d_j,t_j)$ for $\B$. The edit proof validates the opening of each projected commitment. In Round~7, every sender selection equation becomes linear in these projected coordinates, notably
\begin{equation}
\begin{aligned}
 O_j-P_j={}&\sum_{k=0}^{n-1}\big(F_{jk}B_{jk}+(a_j F_{jk})K_k\\
        &\qquad -(x_j F_{jk})(C_k-\bar C_k)\big)+t_jY_j^*-u_jG ,
\end{aligned}
 \label{eq:proj}
\end{equation}
alongside the linear relations defining $V_j$, $R_j$, and $A_k^*$. Fixing the projected commitments at Round~2 binds the sender to reuse the exact committed labels, keys, and blinds at Round~7.

\lead{Encryption, Tags, Replies, and Registration Products}
Once ciphertexts or tags are fixed, fresh row and column challenge powers collapse the encryption and tag equations into weighted group checks paired with per-row key proofs. Similarly, a reply proof applies fresh row weights $\delta_k$ to verify $\sum_k\delta_k(C_k-\bar C_k)$, $\sum_k\delta_k K_k$, each $Y_j^*$, and the $\delta$-weighted form of~\eqref{eq:answer}, computed in a second sparse traversal of the local difference log. Reverse unmasking and Round~8 receipts use shared-exponent linear proofs. For registration products~\eqref{eq:reg}, fresh column weights $\beta_i$ chosen after $(L^{\rm reg},B^{\rm reg})$ are fixed reduce each row to two weighted equations sharing $s_k^*=\sum_i\beta_i s_{ki}$; since every residual $B^{\rm reg}_{ki}-X_{ki}D^1_{ki}-s_{ki}K^1_k$ is fixed beforehand, any malformed row vanishes at $\beta$ with probability at most $(n-1)/p$.

\section{Straight-Line Extractable Proof System}\label{sec:extract}
Extracting edits through rewinding would require rolling back interactive state transitions after output release. We instead commit to both the witness and its terminal masking row before the verifier draws random-oracle challenges, enabling straight-line knowledge extraction directly from the adversary's pre-draw oracle queries~\cite{afkr,rt}.

\subsection{Degree-Three Row Folding}\label{sec:fold}
Tables, edits, and selections consist of uniform witness rows $v_j$ committed as $D_j^{\rm row}=\ip{v_j}{E}+r_jG$. We combine scalar gates via consecutive powers of a challenge (multiplied by $G$) and group-linear gates via disjoint powers, homogenizing degree-one terms with a variable set to $1$ and moving public constants into the initial claim $C$ (with auxiliary mask target $A=0$).

\lead{Sum-Check Folding Steps}
Running sum-check~\cite{lfkn} over the binary row index folds each adjacent pair of rows into $(1-X)v_{2j}+Xv_{2j+1}$, interpolating public row weights identically. The aggregated gate evaluation $f(X)$ has degree at most three for weighted quadratic gates and at most two for group-linear gates, satisfying $f(0)+f(1)+bJ_b=C$ and $bG=A$ for the running mask $b$. At each folding round, the prover evaluates $f(a)$ at $a\in\{1,-1,2\}$, samples fresh masks $b_a\in\F$, and sends $(f(a)+b_aJ_b,\ b_aG)$. The verifier reconstructs the value at $0$ by subtracting the $a=1$ pair from $(C,A)$ and interpolates both components at a fresh Fiat--Shamir challenge to update $(C,A)$. After $\log_2 \ell$ rounds, the prover holds a single folded row $v=\sum_j\pi_j v_j$ with commitment $D=\sum_j\pi_j D_j^{\rm row}$, where $\pi_j$ are the multilinear interpolation weights.

\lead{Terminal Check}
Let $Q(v,1)G+\Lambda(v)$ denote the folded unmasked relation and write $\Phi(z,e)=Q(z,e)G+e\Lambda(z)$. Using a pre-committed random mask row $(a,r_a)$ and fresh scalars $b_0,b_1\in\F$, the prover publishes
\begin{align*}
 K_0&=\ip{a}{E}+r_aG,& K_1&=Q(a,0)G+b_0J_b,\\
 K_3&=b_0G,& K_4&=b_1G,\\
 K_2&=[X]\Phi(a+Xv,X)+b_1J_b,&&
\end{align*}
receives terminal challenge $e\in\F$, and responds with $z=a+ev$, $r_z=r_a+e\sum_j\pi_j r_j$, and $r_b=b_0+eb_1+e^2b$. Verification checks
\begin{align}
 \ip{z}{E}+r_zG&=K_0+eD,\nonumber\\
 \Phi(z,e)+r_bJ_b&=K_1+eK_2+e^2C,\label{eq:terminal}\\
 r_bG&=K_3+eK_4+e^2A.\nonumber
\end{align}
Standalone linear relations $\Lambda(v)=P$ use the simplified check $\Lambda(z)=\Lambda(a)+eP$.

\subsection{Reed--Solomon Commitment Encoding and Response Linking}\label{sec:encoding}
To bind $\ell$ witness rows of width $w_0$ (including row blinds) alongside the terminal mask row, we partition each row into $b_{\rm enc}=\lceil w_0/c\rceil$ blocks of width $c$ (zero-padded) and append 48 independent uniform blinding blocks, yielding $k=(\ell+1)b_{\rm enc}+48$ vectors $u_j\in\F^{c+1}$ (each carrying an independent commitment blind). The prover publishes block commitments $B_j^{\rm enc}=\Com(u_j)=\sum_{a<c}u_{ja}E^{\rm enc}_a+u_{jc}G$ over dedicated bases, evaluates the vector polynomial $\sum_{j<k}u_j X^j$ across a multiplicative subgroup of size $D_c=2^d$ generated by primitive root $\omega\in\F$, and commits to the evaluations $Y_i$ in a binary Merkle tree~\cite{merkle} using 320-bit salted leaf digests and domain-separated internal nodes.

\lead{Random Sampling and Response Linking}
After fixing $\{B_j^{\rm enc}\}$ and the Merkle root, three 512-bit random-oracle outputs select 48 indices $i_0,\ldots,i_{47}\in\{0,\ldots,D_c-1\}$ with replacement. The prover opens the corresponding leaves and authentication paths. Given a post-opening challenge $\nu\in\F$ and $x_a=\omega^{i_a}$, the verifier checks
\begin{equation}
 \Com\left(\sum_{a=0}^{47}\nu^aY_{i_a}\right)
    =\sum_{j=0}^{k-1}\left(\sum_{a=0}^{47}\nu^a x_a^j\right) B_j^{\rm enc}.
 \label{eq:samples}
\end{equation}
To tie the transmitted folded response (split into $b_{\rm resp}$ blocks $z_h$, where $b_{\rm resp}=b_{\rm enc}$ for uncompressed proofs) back to the encoded data blocks $B_{j,h}$ and mask blocks $B_{a,h}$, a post-response challenge $\beta\in\F$ is drawn and the prover opens a single combined blind $\rho\in\F$ satisfying
\begin{equation}
 \Com\left(\sum_{h<b_{\rm resp}}\beta^h z_h,\rho\right)
       =\sum_{h<b_{\rm resp}}\beta^h\left(B_{a,h}+e\sum_j\pi_j B_{j,h}\right).
 \label{eq:link}
\end{equation}
For tables and edits, the encoding precedes all gate challenges and folding steps; for selections, the short commitments already bind the projected rows, so the prover folds first and encodes only the single terminal row and its mask. To shorten edit proof responses ($w_0=7{,}338$, $b_{\rm enc}=115$), the first $7{,}168$ coordinates are partitioned into four interleaved stripes of length $1{,}792$ ($28$ blocks of width $c=64$ per stripe), leaving a shared tail of $169$ scalars plus the row blind ($3$ tail blocks, hence $b_{\rm resp}=31$); Appendix~\ref{app:stripe} gives the complete prover, verifier, witness layout, soundness, and zero-knowledge simulation proofs for this stripe-compressed edit proof.

\subsection{Modular Straight-Line Extraction and Soundness Chain}\label{sec:sl}
We maintain an append-only random-oracle query table recording all challenge, sampling, and Merkle-node queries. All three draw words are registered atomically upon the first draw query, and rejection-sampling counters share one logical timestamp. Predecessor paths are parsed unambiguously from explicit fixed-length headers, peer signature nonces, and raw chained batch bytes.

Our soundness chain proceeds through five modular intermediate lemmas (formally stated and proved in Appendix~\ref{app:soundness}):
(1)~\emph{Pre-draw opening recovery} (Lemma~\ref{lem:recovery}): freezing the adversary's query prefix $\mathcal{Q}_{\mathcal{A}}^{<\mathrm{draw}}$ prior to the first draw recovers $\{B_j^{\rm enc}\}_{j<k}$ in deterministic worst-case time (two interpolations and one group FFT), failing with probability at most $((k-1)/D_c)^{48}+47/p$;
(2)~\emph{Encoding-to-response consistency} (Lemma~\ref{lem:resp}):~\eqref{eq:link} binds every uncompressed response $z$ to the recovered openings except with probability $(b_{\rm enc}-1)/p$, while stripe-compressed edit proofs (Appendix~\ref{app:stripe}, $b_{\rm resp}=31$) satisfy all three terminal checks~\eqref{eq:terminal} except with probability $(b_{\rm resp}+8)/p$;
(3)~\emph{Row-folding soundness} (Lemma~\ref{lem:fold_sound}): telescoping the unmasked residual $R_r(X)=f_{\rm true}(X)-C_r(X)+\xi A_r(X)$ enforces every row opening and relation except with probability $(4\log_2\ell+3)/p$;
(4)~\emph{Edit legality and state transitions} (Lemma~\ref{lem:edit_legal}): gate aggregation (degree $\le 232{,}736$ at $n=1{,}024,m=32$) enforces distinct legal addresses~\eqref{eq:legalset} and exact updated openings across multi-edit rows and both receiver segments ($Y\to Y^-\to Y'$); and
(5)~\emph{Cross-stage witness binding} (Lemma~\ref{lem:cross_stage}): projected short commitments bind Rounds~6--7 selections to Rounds~2--3 edits and bind all encryption, tag, reply, unmasking, receipt, and registration-product proofs to stored openings (degree $\le n-1$ or $3m+n$).
Combining these five steps with a single joint discrete-log binding reduction and SHA-384 collision resistance yields session-wide extraction:

\begin{lemma}[Session-Wide Computationally Binding History]\label{lem:history}
Combining Lemmas~\ref{lem:recovery}--\ref{lem:cross_stage} with a single joint discrete-logarithm binding reduction and collision resistance of SHA-384, there exists a deterministic online straight-line extractor $\mathcal{E}(\tau_{\le r},\mathcal{Q}_{\mathcal{A}}^{<\mathrm{draw}})$—invoked immediately upon acceptance of each corrupted proof frame (at registration Rounds~2--4 and update Rounds~2--3, strictly prior to Round~5 or Round~7 ideal output release)—such that across any session of up to $\mathcal{R}$ epochs against a statically corrupted $P_i$ ($i\in\{0,1\}$), every accepted transcript fixes a computationally binding legal corrupted state history $\{S_i^{(r)}\}_{r=0}^t$, row blinds, snapshot keys, and edit projections (joining with honest inputs $\{S_{1-i}^{(r)}\}_{r=0}^t$ to determine $\{(X^{(r)},Y^{(r)})\}_{r=0}^t$), failing with probability at most $S_i + \Adv_{\rm DL}(\tau_*) + \Adv_{\rm CR}(\tau_*)$ ($S_i,\tau_*$ in Appendix~\ref{app:budget}).
\end{lemma}

\section{Active Security Analysis}\label{sec:security}

\begin{theorem}[Active Security and Public Transcript Privacy]\label{thm:active}
Under the assumptions of Section~\ref{sec:func} (independent nonzero group bases, authenticated ordered communication, authentic session anchors, classical programmable random oracles for proof/sampling/Merkle hashes, and SHA-384 collision resistance), \crd{} realizes $\mathcal{F}_{\mathrm{buPSI}}$ (Definitions~\ref{def:func} and~\ref{def:active}) for every profile $i\in\{0,1,\mathrm{pub}\}$ via a straight-line simulator $\mathcal{S}_i$ with distinguishing advantage
\begin{equation}
\begin{aligned}
 \epsilon_i\le{}& S_i+[i\ne\mathrm{pub}]\Adv_{\rm DL}(\tau_*)
        +\Adv_{\rm CR}(\tau_*)\\
        &+\frac{(n+1+[i=\mathrm{pub}])p}{p-1}\Adv_{\rm DDH}(\tau_*),
\end{aligned}
 \label{eq:theorem}
\end{equation}
where DDH compares $(G,bG,H,bH)$ against a uniform fourth point, and concrete statistical error bounds $S_i$ and worst-case reduction time $\tau_*$ are specified in Appendix~\ref{app:budget}. Both $\mathcal{S}_i$ and each reduction invoke the adversary once.
\end{theorem}

\begin{corollary}[Public Audit Completeness and Soundness]\label{cor:audit}
The idealized \crd{} protocol satisfies public audit completeness (Definition~\ref{def:aud_comp}) and $\epsilon_{\mathrm{aud}}$-public audit soundness (Definition~\ref{def:aud_sound}), where $\epsilon_{\mathrm{aud}}$ is bounded by the maximum over $i\in\{0,1\}$ of the explicit right-hand side of~\eqref{eq:theorem}. In the concrete implementation (Section~\ref{sec:impl}), bounded rejection sampling adds at most $64(n+3)(U+1)\delta_s$ to completeness error (included in $S_i$), and randomized local verifier batching preserves probability-$1$ completeness on valid transcripts while adding at most $(6+11\mathcal{R})N/p<2^{-198}$ to soundness error across $\mathcal{R}\le 2^{32}-1$ updates.
\end{corollary}

\subsection{Simulator Interfaces and Proof Overview}\label{sec:proof_overview}
We outline the hybrid sequence transforming the real execution ($\mathbf{Game\ 0}$) into the ideal execution with simulator $\mathcal{S}_i$ ($\mathbf{Game\ 5}$); full proofs of Corollary~\ref{cor:audit}, Lemmas~\ref{lem:stmt_sim}--\ref{lem:incidence}, and Games~1--5 appear in Appendix~\ref{app:security}.

\lead{Simulator interfaces}
For corrupted sender ($\mathcal{S}_0$), the simulator extracts $X^{(0)}$ and adaptive edits from $\A$'s oracle queries and produces receiver messages using only public parameters and uniform cached snapshots $(D^1,E^1)$. For corrupted receiver ($\mathcal{S}_1$), the simulator extracts $Y^{(0)}$ and adaptive edits, queries $\mathcal{F}_{\mathrm{buPSI}}$ at registration Round~5 and update Round~7 to learn solely $J^{(0)},\{J^{(t)}\}$, and maintains uniform cached sender snapshots $D^0$. For public observer ($\mathcal{S}_{\mathrm{pub}}$), the simulator relies solely on public parameters, roles, frame lengths, and uniform cached snapshots $(D^0,D^1,E^1)$ to simulate the entire transcript prefix up to $(t_{\rm stop},r_{\rm stop})$.

\lead{Game 1 (Online extraction) and Game 2 (Ideal delivery)}
$\mathbf{Game\ 1}$ invokes $\mathcal{E}(\tau_{\le r},\mathcal{Q}_{\mathcal{A}}^{<\mathrm{draw}})$ (Lemma~\ref{lem:history}) online upon each accepted corrupted frame prior to Round~5/7 output release. $\mathbf{Game\ 2}$ switches honest output delivery to $\mathcal{F}_{\mathrm{buPSI}}$. For corrupted $\A$, using $\A$'s extracted Round~2 openings to define
\begin{align}
 L_{\rm err}&=\sum_{j=0}^{m-1}\lambda_j(P_j-u_jG-q_jD_{k_j i_j}),\nonumber\\
 \Theta_0&=\sum_{j=0}^{m-1}\lambda_j(q_j E_{k_j i_j}+u_jW+w_j\Gamma)
                  +\sum_{k=0}^{n-1}\widetilde b_k Z_k ,\label{eq:honesttheta}
\end{align}
rewrites receiver verification~\eqref{eq:receipt} identically as
\begin{equation}
 \Theta=\Theta_0+\alpha L_{\rm err}.
 \label{eq:exception}
\end{equation}
Any cell substitution with $L_{\rm err}=0$ hits a root of a degree-$(m-1)$ polynomial in $\lambda$. Letting $\mathcal{B}$ denote the first acceptance with $L_{\rm err}\ne 0$, every accepted read prior to $\mathcal{B}$ is exact by Lemma~\ref{lem:split}.

\lead{Game 3 (Statement-only proof simulation)}
One DDH step replaces all honest folding masks and terminal pairs $(K_4,K_2)$ with uniform points, after which all honest proofs are generated by a witness-independent simulator $\mathsf{SimProof}$ that remains executable even after $\mathbf{Game\ 4}$ randomizes public statements.

\begin{lemma}[Statement-Only Proof Simulation]\label{lem:stmt_sim}
For every honest proof instance (folded, stripe-compressed edit, or linear), a PPT simulator $\mathsf{SimProof}$ takes solely public statement points (independent of witness scalars), programs fresh random-oracle addresses in transcript order (draws, folding/stripe, $e$, $\nu$, $\beta$), and outputs a proof satisfying~\eqref{eq:terminal}--\eqref{eq:link} and Appendix~\ref{app:stripe} algebraically on \emph{any} (including randomized, witness-free) public statement. On every true statement, $\Delta(\mathsf{View}_{\rm hyb},\mathsf{View}_{\rm sim})\le\Pr[\mathsf{Bad}_{\rm RO}]$ via four composed bijections (including an invertible Vandermonde map on the $s'$ opened RS evaluations), with $\Pr[\mathsf{Bad}_{\rm RO}]$ bounded by the $128(H_f+S_f+1)(U+1)/(p-1)$ term in Appendix~\ref{app:stat}.
\end{lemma}

\lead{Games 4.0--4.$n$ (Column-wise and final-product DDH)}
Rewriting every honest reply~\eqref{eq:answer} via Lemma~\ref{lem:read} as
\begin{equation}
 B_{jk}=M_{k i_j}G-D_{k i_j}-a_jK_k+x_j(C_k-\bar C_k)+y_jT_k
 \label{eq:rewrite}
\end{equation}
(and replacing $C_k$ by $\hat r_k G$ for $i=\mathrm{pub}$ while keeping $(\alpha,\gamma,\{z_k\})$ known) decouples column exponents across $n$ column hybrids (plus $\mathbf{Game\ 4.}n$ for $i=\mathrm{pub}$).

\begin{lemma}[Keyed-Product Incidence, Sampling, and Computability]\label{lem:incidence}
After~\eqref{eq:rewrite} and Lemma~\ref{lem:stmt_sim}:
(i)~in each $\mathbf{Game\ 4.}c$ ($c<n$) targeting $H_c,T_c$ (plus $H_*$ at $c=n-1,i=0$), every embedded honest left key belongs to a disjoint family ($\{v_k,x_j,z_k\}$ on $H_c$, $\{y_j\}$ on $T_c$, $\{\gamma\}$ on $H_*$) with incidence degree $\le 1$ into the targeted bases;
(ii)~for $i=\mathrm{pub}$, $\mathbf{Game\ 4.}n$ pairs $\{s_{ki}\}\sqcup\{y_j^0\}\sqcup\{y_j^1\}$ with $\{K_k^1\}\sqcup\{V_j^1\}\sqcup\{V_j^0\}$ (degree $1$), sampling $s_{ki}\in\F$ and $V_j^1,V_j^0\in\GG$ over their full domains and rejecting zero solely for $K_k^1$ (distance $\le n/p$); and
(iii)~via a lazily populated session-wide product table $\mathcal{T}[\ell,f,\mathrm{ver}]$, every message across all rounds is computable in polynomial time from the DDH instance, known/extracted scalars, and prior group points.
Each hybrid replaces all targeted products by jointly uniform, independent points with advantage at most $\frac{p}{p-1}\Adv_{\rm DDH}(\tau_*)$ (plus $n/p$ in $\mathbf{Game\ 4.}n$).
\end{lemma}

\lead{Game 5 (Completing the simulators)}
Within the post-$\mathbf{Game\ 3}$ and $\mathbf{Game\ 4.}(n-1)$ hybrid for $i=0$, prior to the first $L_{\rm err}\ne 0$: (a)~$W$ and $\{E_{ki}\}$ are independent of $\alpha$; (b)~all prior Round~8 receipts are simulated by Lemma~\ref{lem:stmt_sim} from public points alone; (c)~all prior checks with $L_{\rm err}=0$ test only $\Theta=\Theta_0$; and (d)~any failure triggers permanent termination (Definition~\ref{def:func}). Hence $\alpha\in\F^*$ remains uniform given the prior history and $\Pr[\mathcal{B}]\le 1/(p-1)$ in this hybrid. For $i=1$, $\mathcal{S}_1$ embeds $J^{(0)}$ at Round~5 and $J'$ at Round~7 (reverse unmasking and a uniform permutation of $Y^-\cap(J\triangle J')$ by Lemma~\ref{lem:split}). For $i=\mathrm{pub}$, $\mathcal{S}_{\mathrm{pub}}$ generates the entire transcript prefix up to any stopping point $(t_{\rm stop},r_{\rm stop})$ from public parameters and fresh randomness alone—establishing computational indistinguishability $\mathsf{Real}\approx_c\mathsf{Ideal}$ (unconditioned on non-abort). Summing all $n+1+[i=\mathrm{pub}]$ DDH steps and statistical/computational bounds completes Theorem~\ref{thm:active} (full details in Appendix~\ref{app:security}).

\needspace{5\baselineskip}
\section{Implementation and Evaluation}\label{sec:eval}

\subsection{Implementation and Systems Optimizations}\label{sec:impl}
We implemented \crd{} in Rust over the Pallas elliptic curve ($y^2=x^3+5$, 255-bit scalar field with $2^{32}$-adic roots of unity, 32-byte canonical scalars) using standard finite-field/curve arithmetic, multi-core worker parallelism, SHA-512 challenge and Merkle hashing, and SHA-384 history chaining. While the protocol supports any even batch size $m$ dividing $n$, our canonical implementation and Appendix~\ref{app:budget} parameters instantiate $N=2^{20}$ ($n=1{,}024$), per-party weight $w=2^{18}=262{,}144$ (25\% universe density), $m=32$ (16 deletions and 16 insertions per party), and refresh stride $s=2$ (one full rotation every 512 updates); we additionally instantiate $N\in\{2^{16},2^{18},2^{22}\}$ in Section~\ref{sec:window}.

Keeping the wire format and proof verification unchanged, our optimized implementation incorporates five systems improvements over an initial reference build:
(1)~\emph{parallel normalization and affine codecs}, chunking batch affine conversion across worker threads and decoding packed points directly into affine coordinates;
(2)~\emph{signed-digit parallel Pippenger MSM~\cite{pippenger} and sparse fast paths}, halving bucket memory across windows and using affine mixed-addition for $\{-1,0,1\}$-dominated RS-Merkle, edit, and table commitments;
(3)~\emph{precomputed affine bases, combs, and twiddles}, caching public and RS bases in affine form, eight-tooth fixed-base combs for $G,H_*$, and per-depth FFT twiddles;
(4)~\emph{sparse evaluation, stripe interpolation, and batched BSGS}, deduplicating repeated draws, evaluating $O_7,O_8,O_9$ via degree-6 Lagrange interpolation (Appendix~\ref{app:stripe}, eliminating three 7,168-wide MSMs per edit proof), and batching receiver BSGS giant steps of 64 via Montgomery inversion over a cached 1,024-entry baby-step table; and
(5)~\emph{randomized verifier batching and asynchronous frame persistence}, batching independent group checks in receipts, refreshes, replies, and registration products with fresh local challenges (preserving probability-$1$ completeness while adding at most $(6+11\mathcal{R})N/p<2^{-198}$ soundness error over $\mathcal{R}\le 2^{32}-1$ updates, Corollary~\ref{cor:audit}) and flushing archived frames on a background thread (reported runtimes measure full TCP protocol execution through Round~8 completion, excluding background disk writes).

\subsection{Experimental Setup and Baselines}\label{sec:setup}
All experiments ran on a Linux host (12th-Gen Intel Core i7-12700H, 14 physical cores, 15.7~GiB host RAM / 9.7~GiB Linux VM) across two isolated containers over a dedicated TCP bridge under symmetric Linux traffic shaping~\cite{revisit,symmetric}: \textbf{LAN} (1~Gbps, 0.2~ms RTT) and \textbf{WAN-200 / WAN-50 / WAN-5} (200 / 50 / 5~Mbps, 80~ms RTT). All communication and memory measurements use binary units ($1\text{ MiB}=2^{20}\text{ B}$, $1\text{ KiB}=2^{10}\text{ B}$). At $w=2^{18}$ and 32 edits per update, we benchmark four published open-source baselines:
\textbf{PICS} (USENIX Security~2026)~\cite{pics} using its open-source Rust implementation (\code{LPN21} profile with both sender and receiver commitments enabled: 16.15~MiB sender + 33.58~MiB receiver = 49.73~MiB total, compared with 44.4~MB in~\cite{pics} under their 32-core server parameters; re-executed per update because commitments are static);
\textbf{VOLE-PSI} (EUROCRYPT~2021 / CCS~2022)~\cite{rs21,rr22} in both its malicious uncommitted OPRF configuration (disabling commitments in the PICS implementation, 30.69~MiB) and its C++ semi-honest \code{libOTe} configuration (\code{plainPSI}~\cite{symmetric}, 7.58~MiB);
\textbf{FastUPSI} (EUROCRYPT~2026)~\cite{symmetric} in both adaptive (\code{cuckoo}) and Path-ORAM (\code{tree}) deletion modes over 7 updates ($+16/-16$ per day from $2^{18}-1$ items); and
\textbf{BMSTZ24} (ASIACRYPT~2024)~\cite{revisit} using its published deletion-enabled implementation (which caps deletions at 25\%, yielding 8 deletions and 24 additions per 32-edit epoch, with both endpoints executing as separate local processes under identical traffic shaping).
Because FastUPSI and BMSTZ24 run single-threaded in their official releases, we report both a \textbf{strict 8-thread comparison} across multi-threaded systems and a \textbf{strict 1-thread comparison} across all systems.

\subsection{Communication Overhead and Amortization}\label{sec:comm}
At $N=2^{20}$, $m=32$, and $s=2$, \crd{} registration transfers 195.41~MiB (including 34.63~MiB of proofs), and every subsequent update transfers 4,915,219~B (\textbf{4.69~MiB}) across eight stages (2.30~MiB from $\A$, 2.39~MiB from $\B$). As illustrated in Figure~\ref{fig:bytes} (Appendix~\ref{app:eval}), query and reply arrays ($98{,}304$ packed points) occupy 64.25\% (3.01~MiB), the eleven RS-Merkle encodings and sampled openings occupy 19.20\% (0.90~MiB), remaining folding and linear proof fields occupy 9.53\% (0.45~MiB), and scheduled refreshes, tags, headers, and signatures occupy 7.02\% (0.33~MiB).

Over $\mathcal{R}$ updates, \crd{}'s projected cumulative communication is $195.41 + 4.69\mathcal{R}$~MiB (delivering $\mathcal{R}+1$ intersections including registration). Figure~\ref{fig:crossover} (Appendix~\ref{app:eval}) contrasts this against repeated executions of BMSTZ24 (108.01~MiB/update), PICS (49.73~MiB/run), malicious VOLE-PSI (30.69~MiB/run), and semi-honest \code{plainPSI} (7.58~MiB/run). Charging static baselines for an equal number of delivered intersections ($49.73(\mathcal{R}+1)$ for PICS), \crd{} breaks even after \textbf{4 updates} against PICS, \textbf{7 updates} against VOLE-PSI, and \textbf{65 updates} against \code{plainPSI}. Even under the more conservative update-only count plotted in Figure~\ref{fig:crossover} (charging static baselines only for the $\mathcal{R}$ updates), \crd{} breaks even after \textbf{2 updates} against BMSTZ24, \textbf{5 updates} against PICS, \textbf{8 updates} against VOLE-PSI, and \textbf{68 updates} against \code{plainPSI}. Against semi-honest FastUPSI-cuckoo (2.03~MiB amortized, 13.11~MiB worst-case rebuild), \crd{} incurs $2.31\times$ higher amortized traffic and a fixed per-update transfer $2.80\times$ smaller than FastUPSI-cuckoo's peak day.

\subsection{End-to-End Runtime Across Network Regimes}\label{sec:runtime}
Table~\ref{tab:multithread} reports the \textbf{8-thread} two-container comparison across LAN and three WAN regimes, including both isolated 7-update sessions and five back-to-back independent sessions (fresh keys, inputs, and randomness) with interquartile ranges (IQRs). Table~\ref{tab:singlethread} reports the \textbf{1-thread} comparison, grouped into malicious/committed protocols and semi-honest reference baselines.

\begin{table*}[t]
\centering\footnotesize
\setlength{\tabcolsep}{3.2pt}
\caption{Eight-thread two-container comparison ($w=2^{18}$, $m=32$). Top block: isolated 7-update median per-update time (3 on WAN-5; \crd{} registration takes 73.56~s LAN, 85.24~s WAN-200, 110.32~s WAN-50, 413.78~s WAN-5). Bottom block: five back-to-back independent sessions reporting median (IQR) and ratio of medians.}
\label{tab:multithread}
\begin{tabular*}{\linewidth}{@{\extracolsep{\fill}}lrrrrrrr@{}}
\toprule
Protocol (8 Threads) & Comm. & LAN & WAN-200 & WAN-50 & WAN-5 & Pub.\ Ver. & Peak RSS \\
 & (MiB) & (s) & (s) & (s) & (s) & (s) & (P0/P1, MiB) \\
\midrule
\textbf{\crd{} (Ours)} & \textbf{4.69} & \textbf{3.84} & \textbf{5.85} & \textbf{5.96} & \textbf{11.75} & \textbf{0.92} & \textbf{1,077 / 1,002} \\
PICS~\cite{pics} & 49.73 & 8.37 & 13.67 & 18.83 & 94.61 & \no & 1,541 / 2,657 \\
VOLE-PSI (uncommitted)~\cite{rs21,rr22} & 30.69 & 4.74 & 9.92 & 14.39 & 59.80 & \no & 1,389 / 2,481 \\
\midrule
\multicolumn{8}{@{}l}{\textit{Five independent back-to-back sessions — median (IQR)}} \\
\textbf{\crd{} (Ours)} & \textbf{4.69} & \textbf{5.43} (0.74) & --- & \textbf{6.64} (1.34) & --- & 1.36 (0.14) & 1,072 / 1,002 \\
PICS~\cite{pics} & 49.73 & 10.05 (1.33) & --- & 22.36 (6.54) & --- & \no & 1,541 / 2,657 \\
Ratio of medians (PICS / CR) & 10.60$\times$ & 1.85$\times$ & --- & 3.37$\times$ & --- & --- & --- \\
\bottomrule
\end{tabular*}
\end{table*}

\begin{table*}[t]
\centering\footnotesize
\setlength{\tabcolsep}{3.4pt}
\caption{Single-thread comparison ($w=2^{18}$, $m=32$), grouped by security model. FastUPSI reports amortized / worst-case daily cost over 7 updates; \code{plainPSI} reports protocol runtime.}
\label{tab:singlethread}
\begin{tabular*}{\linewidth}{@{\extracolsep{\fill}}llrrrrr@{}}
\toprule
Protocol (1 Thread) & Model & Comm. & LAN & WAN-50 & WAN-5 & Peak RSS \\
 & & (MiB) & (s) & (s) & (s) & (P0/P1, MiB) \\
\midrule
\multicolumn{7}{@{}l}{\textit{Malicious \& Committed Protocols}} \\
\textbf{\crd{} (Ours)} & Malicious + Audit & \textbf{4.69} & 16.00 & \textbf{20.72} & \textbf{26.59} & \textbf{1,007 / 922} \\
PICS~\cite{pics} & Malicious (Commit) & 49.73 & 13.96 & 31.93 & 105.30 & 1,541 / 1,569 \\
VOLE-PSI~\cite{rs21,rr22} & Malicious (Static) & 30.69 & \textbf{11.02} & 21.45 & 68.08 & 1,389 / 1,393 \\
\midrule
\multicolumn{7}{@{}l}{\textit{Semi-Honest Reference Baselines}} \\
BMSTZ24~\cite{revisit} & Semi-honest (UPSI) & 108.01 & 177.33 & 198.65 & --- & 3,880 / 3,920 \\
FastUPSI-tree~\cite{symmetric} & Semi-honest (UPSI) & 0.41 / 0.42 & 4.05 / 4.50 & 5.36 / 5.70 & 6.55 / 7.12 & 1,062 / 1,062 \\
FastUPSI-cuckoo~\cite{symmetric} & Semi-honest (UPSI) & 2.03 / 13.11 & 1.00 / 2.01 & 2.51 / 5.87 & 5.51 / 26.07 & 384 / 363 \\
\code{libOTe plainPSI}~\cite{rr22} & Semi-honest (Static) & 7.58 & 1.91 & 4.35 & 15.88 & 115 / 29 \\
\bottomrule
\end{tabular*}
\end{table*}

\lead{Comparison with Malicious and Committed Baselines}
At 8 threads (Table~\ref{tab:multithread} and Figure~\ref{fig:wanbars} in Appendix~\ref{app:eval}), \crd{} outperforms PICS across every network setting: by $2.18\times$ on LAN (3.84~s vs.\ 8.37~s), $2.34\times$ on WAN-200 (5.85~s vs.\ 13.67~s), $3.16\times$ on WAN-50 (5.96~s vs.\ 18.83~s), and $8.05\times$ on WAN-5 (11.75~s vs.\ 94.61~s), while reducing receiver peak memory by $2.65\times$ (1,002~MiB vs.\ 2,657~MiB). Across five back-to-back independent sessions (Table~\ref{tab:multithread}, bottom), both systems shift upward under sustained multi-session load, preserving median-to-median ratios of $1.85\times$ on LAN (5.43~s vs.\ 10.05~s) and $3.37\times$ on WAN-50 (6.64~s vs.\ 22.36~s). Including registration time under the conservative update-only baseline count, projected cumulative runtime crosses PICS at 5 updates on WAN-5, 9 on WAN-50, 11 on WAN-200, and 17 on LAN (4, 8, 10, and 15 updates under equal intersection counts). On a single thread (Table~\ref{tab:singlethread}), PICS (13.96~s) and VOLE-PSI (11.02~s) run faster on unconstrained LAN than \crd{} (16.00~s), reflecting that \crd{}'s runtime gains stem from low communication, incremental state updates, and multi-core curve/FFT parallelism; once bandwidth becomes constrained on WAN-50 and WAN-5, \crd{}'s $10.6\times$ smaller update transfer overtakes both PICS and VOLE-PSI even on a single thread (20.72~s vs.\ 31.93~s / 21.45~s on WAN-50, and 26.59~s vs.\ 105.30~s / 68.08~s on WAN-5—a $3.96\times$ single-thread speedup over PICS and $2.56\times$ over VOLE-PSI). \crd{} also surpasses uncommitted malicious VOLE-PSI at 8 threads across all four regimes ($1.23\times$ on LAN to $5.09\times$ on WAN-5).

\lead{Comparison with Semi-Honest Updatable and Static Baselines}
In single-threaded execution (Table~\ref{tab:singlethread}), \crd{} runs $11.1\times$ faster on LAN (16.00~s vs.\ 177.33~s) and $9.59\times$ faster on WAN-50 (20.72~s vs.\ 198.65~s) than BMSTZ24~\cite{revisit}, with $23.0\times$ lower update traffic and $4.0\times$ lower per-party memory. Relative to symmetric-key semi-honest baselines (FastUPSI~\cite{symmetric} and \code{plainPSI}~\cite{rr22}), Table~\ref{tab:singlethread} quantifies the concrete overhead of elliptic-curve commitments and straight-line proofs over binary-field VOLE: on LAN, single-threaded FastUPSI-cuckoo averages 1.00~s (worst-case 2.01~s), FastUPSI-tree averages 4.05~s (worst-case 4.50~s), and \code{plainPSI} runs in 1.91~s. On low-bandwidth WAN-5, where communication dominates, 8-thread \crd{} (11.75~s, fixed 4.69~MiB) completes faster than re-executing single-threaded \code{plainPSI} (15.88~s, 7.58~MiB) and FastUPSI-cuckoo's worst-case rebuild day (26.07~s, 13.11~MiB), while FastUPSI-cuckoo's amortized day (5.51~s) and FastUPSI-tree's worst-case day (7.12~s) remain faster under the weaker semi-honest model.

\subsection{Complexity, Parallel Scaling, Full-Rotation Execution, and Audit Cost}\label{sec:window}
For a party holding $L\le mn/s$ active difference entries at reply time over $N=n^2$ addresses, each update incurs:
\textbf{state accesses} $O(sn+mn+L)=O((s+m+m/s)\sqrt{N})$;
\textbf{communication} $O((s+m)\sqrt{N})$ (invariant in $L$);
\textbf{prover computation} $O(sn+mn+mL+m^2)=O((s+m+m^2/s)\sqrt{N}+m^2)$ group operations plus $\tilde{O}(m\sqrt{N})$ field/hash operations for RS FFTs and Merkle trees; and
\textbf{verifier computation} $O((s+m)\sqrt{N})$ group operations plus $\tilde{O}(m\sqrt{N})$ field/hash operations, independent of $L$.
For fixed $m,s$, state accesses and communication scale as $O(\sqrt{N})$, while prover and verifier computation scale as $\tilde{O}(\sqrt{N})$. Table~\ref{tab:scaling} (Appendix~\ref{app:eval}) details thread scaling and systems optimization speedups: at 8 threads on LAN, the optimizations in Section~\ref{sec:impl} accelerate updates by $1.88\times$ (7.23~s to 3.84~s), combined proof generation by $1.95\times$ (4.49~s to 2.30~s), registration by $1.43\times$ (105.03~s to 73.56~s), and incremental public verification by $2.14\times$ (1.98~s to 0.92~s), while passing cross-verification under the unmodified reference verifier.

\begin{table*}[t]
\centering\footnotesize
\setlength{\tabcolsep}{2.6pt}
\caption{Universe scaling and density ($m=32$, $s=2$) on two-container LAN at 8 threads (continuous multi-size sweep). PICS uses its best LPN profile per $w$ (\code{LPN17} at $2^{14},2^{16}$; \code{LPN21} at $2^{18},2^{20}$).}
\label{tab:univscale}
\begin{tabular*}{\linewidth}{@{\extracolsep{\fill}}ccrrrrrr@{}}
\toprule
$N\ (n)$ & $w$ (dens.) & CR Reg. & CR Update & CR Ver. & CR RSS (P0/P1) & PICS (Comm./Time) & Ratio (C / T) \\
 & & (MiB / s) & (MiB / s) & (s) & (MiB) & (MiB / s) & (vs.\ PICS) \\
\midrule
$2^{16}\ (256)$   & $2^{14}$ (25\%)   &  12.90 /   8.72 & \textbf{1.63} / 2.24 & 0.59 &    98 /    76 &  11.76 /  1.49 &  7.21$\times$ / 0.67$\times$ \\
$2^{18}\ (512)$   & $2^{16}$ (25\%)   &  49.66 /  28.04 & \textbf{2.66} / 3.01 & 0.76 &   297 /   249 &  18.03 /  1.96 &  6.78$\times$ / 0.65$\times$ \\
$2^{20}\ (1024)$  & $2^{18}$ (25\%)   & 195.41 /  97.31 & \textbf{4.69} / 5.17 & 1.23 & 1,076 / 1,002 &  49.73 / 10.76 & 10.60$\times$ / 2.08$\times$ \\
$2^{22}\ (2048)$  & $2^{20}$ (25\%)   & 775.83 / 422.42 & \textbf{8.75} / 9.43 & 2.65 & 4,016 / 3,800 & 143.79 / 51.95 & \textbf{16.43$\times$} / \textbf{5.51$\times$} \\
\midrule
$2^{22}\ (2048)$  & $2^{18}$ (6.25\%) & 775.83 / 366.92 & \textbf{8.75} / \textbf{8.85} & 2.38 & 4,011 / 3,800 & 49.73 / 10.76 & 5.68$\times$ / 1.22$\times$ \\
\bottomrule
\end{tabular*}
\end{table*}

\lead{Universe Scaling and Density Across $N\in\{2^{16},2^{18},2^{20},2^{22}\}$}
We instantiated \crd{} across a $64\times$ universe span from $N=2^{16}$ ($w=2^{14}$) to $N=2^{22}$ ($w=2^{20}=1{,}048{,}576$) at 25\% density ($m=32, s=2$), plus a sparser 6.25\% density point ($N=2^{22}, w=2^{18}$), scaling RS-Merkle depth $d$ to preserve $(k-1)/2^d < 1/24$ ($\theta<2^{-211}$; Appendix~\ref{app:budget} evaluates the full numerical error budget for canonical $N=2^{20},m=32,s=2$). Table~\ref{tab:univscale} (and Figure~\ref{fig:univscale}, Appendix~\ref{app:eval}) reports continuous 8-thread two-container LAN sweeps alongside PICS (matching the sustained-load regime of Table~\ref{tab:multithread}: 5.17~s vs.\ 10.76~s at $N=2^{20}$, $2.08\times$); every scale passed exact $N$-bit intersection checks and public auditing.

Across $N=2^{16}$ to $2^{22}$, \crd{} update traffic fits $C(N)\approx 0.621+0.00397\sqrt{N}$~MiB within 0.01~MiB (1.63 to 8.75~MiB), LAN latency grows $4.21\times$ (2.24 to 9.43~s), and incremental verification stays at 0.59--2.65~s. By contrast, PICS traffic grows $12.2\times$ (11.76 to 143.79~MiB), LAN latency rises $34.9\times$ (1.49 to 51.95~s), and receiver RSS hits 6,400~MiB vs.\ \crd{}'s 3,800~MiB ($1.68\times$ lower). While PICS is faster on LAN for tiny sets ($w\le 2^{16}$), \crd{} crosses over at $w\ge 2^{18}$, reaching $16.43\times$ smaller update traffic and $5.51\times$ faster LAN updates at $w=2^{20}$ (cumulative traffic break-even at 6 updates, or 5 under equal intersection counts; LAN runtime at 10). At 6.25\% density ($N=2^{22}, w=2^{18}$), \crd{} still beats PICS by $5.68\times$ in bandwidth (8.75 vs.\ 49.73~MiB, break-even at 19 updates / 18 equal-output) and $1.22\times$ in LAN time (8.85 vs.\ 10.76~s, 2.38~s verify), with registration dropping to 366.92~s.

\lead{Full 512-Update Rotation and Public Audit Costs}
In a continuous 512-update two-container LAN session (14 threads; Figure~\ref{fig:rotation512}, Appendix~\ref{app:eval}), active difference logs climb from $(32,16)$ and stabilize at $(8{,}093,8{,}103)$ (peaks $8{,}099, 8{,}125$, matching the repeat-flip steady-state expectation $\approx 8{,}095$ below $L_{\max}/2=8{,}192$). Inter-update latency across epochs~2--512 had median 4.59~s (IQR 0.36~s, p95 5.36~s, max 6.22~s), moving only $+2.2\%$ from 4.50~s (epochs~2--64) to 4.60~s (epochs~385--512). All $512 \times 2^{20}$ plaintext intersection bits matched the oracle, and in the synthetic full-window worst case ($L_0=16{,}384, L_1=16{,}368$, 65,504 sparse visits; Table~\ref{tab:scaling}), proving takes 2.21~s and verification stays at 0.92~s.

For public auditing, \emph{online verifier state} is $<0.3$~MiB, \emph{peak verifier RSS} is 774.3~MiB (vs.\ 773.8~MiB for 7 updates), and \emph{archived transcript storage} across all 4,101 frames (512 updates) is 2,595.42~MiB (2.53~GiB). At 14 threads, \textbf{registration verification} takes 21.37~s (24.15~s at 8t; 27.12~s in the 512-update run), \textbf{incremental verification} takes median 0.92~s at 8t in bursts (1.19~s, IQR 0.12~s in the 512-update run), and \textbf{full-history 512-update audit} from an empty state completes in 651.1~s (10.85~min). We further validated the implementation against a suite of 39 automated unit and adversarial-rejection tests covering hidden-cell substitution rejection, edit-legality soundness (illegal deletions and insertions, duplicates, malformed signs or weights, and tampered blinds), multi-edit rows across 32,400 cross-party overlap patterns, chained transcript-tamper rejection, pre-draw Vandermonde recovery, and statement-only proof simulation accepted by the unmodified verifier.

\section{Conclusion}\label{sec:conclusion}
We presented \crd{}, an actively secure protocol for verifiable bilateral substitutions in PSI over a dense public universe. Partitioning the receiver's revised set into retained records and insertions reconciles simultaneous edits while bounding update communication and state accesses to $O(\sqrt{N})$ and computation to $\tilde{O}(\sqrt{N})$ for fixed $m,s$. Straight-line extraction and a DDH hybrid sequence establish active security and public verification of committed state transitions and intersection correctness under one static corruption. At $w=2^{18}, m=32$, \crd{} transfers a fixed 4.69~MiB per update ($10.6\times$ below PICS), runs $1.85\times$--$8.05\times$ faster than PICS across LAN/WAN, achieves 0.92~s eight-thread incremental verification, sustains stable latency over 512 continuous updates, and reaches $16.4\times$ bandwidth and $5.51\times$ LAN runtime gains over PICS at $N=2^{22}$ ($w=2^{20}$).

\clearpage
\section*{Ethical Considerations}
This work develops a cryptographic protocol for verifiable bilateral updates in private set intersection, enabling two organizations to reconcile evolving private datasets while supporting independent public verification of committed state transitions. All evaluations in Section~\ref{sec:eval} execute exclusively on synthetically generated random index sets inside isolated local containers, involving solely synthetic data and avoiding any human subjects, personal identifiable records, live production watchlists, or third-party user datasets. From a broader deployment perspective, verifiable private set intersection strengthens data minimization by concealing non-matching records, edit locations, and intersection cardinality from external auditors while deterring silent omission of committed entries; as formalized in Definition~\ref{def:aud_sound}, cryptographic public auditability certifies adherence to committed sets and legal substitution rules under one static corruption, while external institutional and legal governance handles the real-world provenance and authorization of initial database records.

\section*{Open Science}
In accordance with the USENIX Security Open Science policy, we commit to releasing the complete research artifacts required to reproduce all security checks and empirical benchmarks reported in this paper. The artifact package includes the Rust prototype of \crd{} (reference and optimized implementations, wire-format documentation, and all 39 automated unit and adversarial-rejection tests), the multi-scale instantiation suite for $N\in\{2^{16},2^{18},2^{20},2^{22}\}$, the two-container Docker benchmark harness with traffic-shaping scripts and baseline configurations (for PICS, VOLE-PSI, FastUPSI, and BMSTZ24), and the full measurement records underlying Tables~\ref{tab:multithread}--\ref{tab:univscale}, Table~\ref{tab:scaling}, and Figures~\ref{fig:bytes}--\ref{fig:rotation512}. All artifacts will be provided in an anonymized archive for artifact evaluation and published under an open-source license upon publication.

\clearpage
\begingroup
\phantomsection

\endgroup

\clearpage
\appendix
\section{Full Soundness and Extraction Proofs}\label{app:soundness}
This appendix gives the formal statements and complete proofs of Lemmas~\ref{lem:recovery}--\ref{lem:cross_stage} summarized in Section~\ref{sec:sl}, together with the complete proof of Lemma~\ref{lem:history}.

\begin{lemma}[Pre-Draw Opening Recovery]\label{lem:recovery}
Excluding digest collisions and late hits on previously fixed digests, there exists a deterministic online extractor $\mathcal{E}_{\rm enc}(\tau_{\le r},\mathcal{Q}_{\mathcal{A}}^{<\mathrm{draw}})$ operating solely on the transcript prefix $\tau_{\le r}$ and the adversary's random-oracle query prefix $\mathcal{Q}_{\mathcal{A}}^{<\mathrm{draw}}$ frozen immediately prior to the first draw request of the proof at round $r$, such that for any candidate draw prefix the probability of verifier acceptance accompanied by unrecoverable openings of $\{B_j^{\rm enc}\}_{j<k}$ is at most $((k-1)/D_c)^{48}+47/p$. Recovery executes in deterministic worst-case time bounded by two vector interpolations and one group FFT.
\end{lemma}
\begin{proof}
Freeze the oracle table immediately prior to the first draw request. Traversing previously registered Merkle edges from the root identifies at most one canonical leaf per position; any accepted opening must already lie on a reachable path unless a later query collides with an existing node digest. Let $I$ be the set of reachable leaf positions satisfying $\Com(Y_i)=\sum_{j<k}\omega^{ij}B_j^{\rm enc}$. If $|I|<k$, all 48 independent draws land inside $I$ with probability at most $((k-1)/D_c)^{48}$; any sample outside $I$ either fails Merkle path verification or yields a nonzero degree-47 discrepancy polynomial in~\eqref{eq:samples} vanishing at $\nu$ with probability at most $47/p$. Whenever $|I|\ge k$, interpolating each coordinate from the first $k$ valid positions recovers $\{u_j\}$ directly, because the linear commitment map commutes with the inverse Vandermonde matrix. Attempting interpolation on the first $k$ reachable leaves first, and falling back at most once to a group FFT over $\{B_j^{\rm enc}\}$ to filter valid leaves, bounds worst-case recovery to two interpolations and one group FFT.
\end{proof}

\begin{lemma}[Encoding-to-Response Consistency]\label{lem:resp}
Conditioned on successful pre-draw recovery of block openings $\{u_{j,h},u_{a,h}\}$ from Lemma~\ref{lem:recovery} and on computational binding of $\Com$, every accepted uncompressed response $z$ satisfies $z_h = u_{a,h} + e\sum_j \pi_j u_{j,h}$ for all $h<b_{\rm enc}$ except with probability at most $(b_{\rm enc}-1)/p$. For stripe-compressed edit proofs ($b_{\rm resp}=31$ blocks on the compressed response, Appendix~\ref{app:stripe}), the recovered uncompressed vector $z^* = a + e\sum_j\pi_j v_j$ satisfies all three terminal equations~\eqref{eq:terminal} except with probability at most $(b_{\rm resp}+8)/p$.
\end{lemma}
\begin{proof}
In~\eqref{eq:link}, the right-hand side opens to $\bigl(\sum_{h<b_{\rm enc}}\beta^h(u_{a,h}+e\sum_j\pi_j u_{j,h}),\,\rho^*\bigr)$ using the recovered blinds. If $z_h\ne u_{a,h}+e\sum_j\pi_j u_{j,h}$ for some block $h$, the difference forms a nonzero polynomial of degree at most $b_{\rm enc}-1$ in $\beta$ whose coefficients are fixed before $\beta$ is drawn. Outside a root of this polynomial (probability at most $(b_{\rm enc}-1)/p$), the two sides of~\eqref{eq:link} yield two distinct openings of one Pedersen commitment. For stripe-compressed edit proofs, Lemma~\ref{lem:stripe_sound} in Appendix~\ref{app:stripe} proves that degree-6 opening checks, degree-9 relation checks, the direct auxiliary scalar check, and endpoint sums lift agreement at the stripe challenge $x$ to all three terminal equations on $z^*$ with failure probability at most $(b_{\rm resp}+8)/p$.
\end{proof}

\begin{lemma}[Row-Folding Soundness]\label{lem:fold_sound}
Conditioned on Lemma~\ref{lem:resp} and commitment binding, if a folded proof over rows $\{v_j,r_j\}_{j<\ell}$ passes~\eqref{eq:terminal}, then (i)~$D_j^{\rm row}=\ip{v_j}{E}+r_jG$ for every $j<\ell$, and (ii)~every row $v_j$ satisfies the aggregated scalar quadratic and group-linear relations, except with probability at most $(4\log_2\ell + 3)/p$ per candidate folding transcript.
\end{lemma}
\begin{proof}
Write $J_b=\xi G$ solely for analysis. For the commitment opening check $\ip{z}{E}+r_zG=K_0+eD$, substituting $z=a+ev$ and $r_z=r_a+e\sum_j\pi_jr_j$ yields a linear polynomial in $e$ whose slope is $\sum_j\pi_j(\ip{v_j}{E}+r_jG-D_j^{\rm row})$. Because the row commitments and recovered rows are fixed prior to $e$, a nonzero discrepancy vanishes at $e$ with probability at most $1/p$; induction over the $\log_2\ell$ multilinear folding challenges then isolates each individual row opening with failure at most $(\log_2\ell)/p$. For the relation check, subtract $\xi$ times the third equation of~\eqref{eq:terminal} from the second: the coefficient of $e^2$ equals $Q(v,1)G+\Lambda(v)-(C-\xi A)$, which vanishes for a nonzero residual with probability at most $2/p$. At each folding round $r$, define the unmasked residual $R_r(X)=f_{\rm true}(X)-\bigl(C_r(X)-\xi A_r(X)\bigr)=f_{\rm true}(X)-C_r(X)+\xi A_r(X)$, where $f_{\rm true}$ evaluates the gates on the interpolated recovered rows. Because $f_{\rm true}(0)+f_{\rm true}(1)=f_{{\rm true},r-1}(z_{r-1})$ and the verifier reconstructs $(C_r(0),A_r(0))=(C_{r-1}(z_{r-1})-C_r(1),\,A_{r-1}(z_{r-1})-A_r(1))$, the residuals telescope as $R_r(0)+R_r(1)=R_{r-1}(z_{r-1})$. Since $\deg(R_r)\le 3$, a nonzero parent residual implies $R_r(X)\not\equiv 0$, which vanishes at the round challenge with probability at most $3/p$, contributing $(3\log_2\ell)/p$ across $\log_2\ell$ rounds. Taking a union bound over all four terms yields $(1 + \log_2\ell + 2 + 3\log_2\ell)/p = (4\log_2\ell+3)/p$.
\end{proof}

\begin{lemma}[Edit Legality and State-Transition Consistency]\label{lem:edit_legal}
Assume prior row commitments $\{C_k^{\rm old}\}$ open to binary matrix $M^{\rm old}$ with known blinds $\{r_k^{\rm old}\}$. Conditioned on Lemma~\ref{lem:fold_sound} and commitment binding, every accepted Round~2 or Round~3 edit proof yields $m$ pairwise distinct addresses $(k_j,i_j)$ and signs $\sigma_j\in\{-1,+1\}$ satisfying~\eqref{eq:legalset}, and fixes exact openings $(M^{\rm after},\{r_k^{\rm after}\})$ of $\{C_k^{\rm after}\}$—including across both receiver transition segments ($Y\to Y^-\to Y'$) and rows receiving multiple edits in one batch—except for vanishing of the gate-aggregation challenge (degree at most $232{,}736$ at $n=1{,}024, m=32$).
\end{lemma}
\begin{proof}
Aggregating all scalar and group-linear gates via disjoint powers of the challenge $\rho$ fixes a single polynomial in $\rho$ of degree at most $232{,}736$ whose coefficients are determined by the recovered rows $\{v_j\}$ and public commitments prior to $\rho$. Outside a root of this polynomial, every individual gate holds: $h_j$ and $d_j$ are binary with unit sum, selecting unique $(k_j,i_j)$ with label $q_j=1+i_j+nk_j$; inverse witnesses $(q_j-q_l)\eta_{jl}=1$ enforce pairwise distinctness across all $j\ne l$;~\eqref{eq:prior} equates $m_j$ and $\rho_j$ to the stored opening of $C_{k_j}^{\rm old}$ by binding;~\eqref{eq:legal} forces $\sigma_j=1-2m_{j,i_j}\in\{-1,+1\}$, guaranteeing deletions target $1$-bits and insertions target $0$-bits; and the sign-sum constraints enforce $|\Del_b|=|\Ins_b|=m/2$. Finally, because $U_j=H_{i_j}+a_jG$ holds by the query-point check,~\eqref{eq:transition} directly determines $r_k^{\rm after}=r_k^{\rm before}+\ell_k+\sum_{j\in\mathcal{B}}\sigma_j d_{jk}a_j$ and flips exactly the edited columns in row $k$ even when multiple $j\in\mathcal{B}$ share the same row $k$.
\end{proof}

\begin{lemma}[Cross-Stage Witness Binding]\label{lem:cross_stage}
Conditioned on Lemmas~\ref{lem:recovery}--\ref{lem:edit_legal} and commitment binding:
(i)~every accepted Round~6 or Round~7 selection proof uses the exact labels $q_j$, addresses $(k_j,i_j)$, query keys $x_j$, blinds $a_j$, and selection randomness committed at Rounds~2--3; and
(ii)~every accepted encryption, tag, reply, unmasking, receipt, and registration-product proof binds its transmitted ciphertexts, tags, and replies to the stored openings of the committed rows and keys, except for roots of the respective post-fixation aggregation polynomials (each of degree at most $n-1$ or $3m+n$).
\end{lemma}
\begin{proof}
For~(i), the Round~2--3 edit proof enforces equality between the projected short commitments $C_j^{\rm short}$ and the quadratic/linear sub-witnesses $(F_j,x_jF_j,a_jF_j,t_j,u_j,w_j,b)$ (or $(d_j,t_j)$ for $\B$). During Rounds~6--7, row folding operates directly over $\{C_j^{\rm short}\}$, producing a folded commitment $D=\sum_j\pi_j C_j^{\rm short}$. By Lemma~\ref{lem:resp}, the single encoded terminal row opens $D$; any discrepancy against the fold of the Round~2--3 projected openings yields a binding collision on $D$ or a terminal-challenge root ($1/p$). Because all target points $(V_j,O_j,P_j,R_j,A_k^*)$ are fixed prior to the selection batching challenge, every individual equation~\eqref{eq:proj} holds outside a root of degree at most $3m+n$. For~(ii), in every weighted linear proof, the matrix of ciphertexts, tags, replies, or registration products is fixed in the transcript before row/column power weights are sampled. Any nonzero entry discrepancy defines a fixed nonzero univariate (or bivariate) polynomial that vanishes with probability at most $(n-1)/p$ per dimension, and the standalone linear opening check $z=a+ev$ enforces every weighted relation directly.
\end{proof}

\lead{Proof of Lemma~\ref{lem:history} (Session-Wide Computationally Binding History)}
For joint binding, embed a discrete-log challenge $D_{\rm DL}$ into every distinct commitment base by sampling independent $(a_j,b_j)\in\F^2$ and setting $E_j=a_jG+b_jD_{\rm DL}$ (rejecting zero points and reusing identical bases across occurrences). Conditional on $\{E_j\}$, the slopes $\{b_j\}$ remain uniform. At the first computable pair of conflicting openings on any base subset, combining coefficients on repeated bases yields a nonzero message difference whose inner product with the hidden slopes $\{b_j\}$ vanishes with probability $1/p$; outside this event, the conflicting pair directly outputs $\log_G D_{\rm DL}$ in one run with zero guesses of epoch or relation. Inductively applying Lemmas~\ref{lem:recovery}--\ref{lem:cross_stage} from registration ($t=0$) through epoch $t$ constructs a single legal state history; two distinct accepted histories sharing authentic anchors $(h_0,h_t)$ yield a SHA-384 collision at their first merging frame digest.\hfill$\square$

\section{Full Active Security and Simulation Proofs}\label{app:security}
This appendix provides the complete proofs of Corollary~\ref{cor:audit}, Lemmas~\ref{lem:stmt_sim}--\ref{lem:incidence}, and Games~1--5 establishing Theorem~\ref{thm:active}.

\subsection{Proof of Corollary~\ref{cor:audit}}\label{app:cor_proof}
Completeness follows directly from Lemmas~\ref{lem:split}--\ref{lem:read},~\eqref{eq:receipt}, and the algebraic identities of Sections~\ref{sec:relations}--\ref{sec:extract}. For soundness against corrupted $P_i$ ($i\in\{0,1\}$), the online proof-level extractor $\mathcal{E}(\tau_{\le r},\mathcal{Q}_{\mathcal{A}}^{<\mathrm{draw}})$ of Lemma~\ref{lem:history} accesses solely transcript prefixes and the adversary's pre-draw random-oracle query prefix (while $\mathsf{Verify}$ inspects only $(\mathsf{pp},\tau,t,h_0,h_t)$), recovering a computationally binding legal history $\{S_i^{(r)}\}_{r=0}^t$ for the corrupted party; joining this with the experiment's honest inputs $\{S_{1-i}^{(r)}\}_{r=0}^t$ (bound to $P_{1-i}$'s commitments by completeness) yields $\{(X^{(r)},Y^{(r)})\}_{r=0}^t$ whose anchors resist forgery up to $S_i+\Adv_{\rm DL}(\tau_*)+\Adv_{\rm CR}(\tau_*)$. When $i=0$, Section~\ref{sec:proof_overview} and the $n+1$ DDH hybrids further bound the probability that any accepted Round~7 message uses a forged cached cell $L_{\rm err}\ne 0$ by $1/(p-1)$ (included in $S_0$) plus $\frac{(n+1)p}{p-1}\Adv_{\rm DDH}(\tau_*)$, ensuring honest $\B$'s delivered outputs equal $X^{(r)}\cap Y^{(r)}$ for all $0\le r\le t$. For the batched verifier of Section~\ref{sec:impl}, each of the at most $6+11\mathcal{R}$ batched group equations has degree at most $N-1$ in its fresh local batching challenge, contributing at most $(6+11\mathcal{R})N/p$ by union bound.\hfill$\square$

\subsection{Games 1--3 and Proof of Lemma~\ref{lem:stmt_sim}}\label{sec:zk}
\lead{Games 1 and 2}
$\mathbf{Game\ 1}$ augments $\mathbf{Game\ 0}$ with the executable online extractor $\mathcal{E}(\tau_{\le r},\mathcal{Q}_{\mathcal{A}}^{<\mathrm{draw}})$ of Lemma~\ref{lem:history}: the challenger runs normal verification first, preserves ordinary rejection, and extracts corrupted witnesses immediately upon accepting each advancing proof frame (strictly prior to Round~5 or Round~7 ideal output release), aborting on any consistency failure or SHA-384 collision. All subsequent games retain these exact stopping rules. In $\mathbf{Game\ 2}$, honest output delivery switches to $\mathcal{F}_{\mathrm{buPSI}}$; for corrupted $\B$, registration products~\eqref{eq:reg} and verified reverse/forward reads ensure exact delivery via Lemmas~\ref{lem:split}, \ref{lem:read}, and~\ref{lem:cross_stage}, while for corrupted $\A$,~\eqref{eq:honesttheta}--\eqref{eq:exception} isolate $\mathcal{B}$ (first acceptance with $L_{\rm err}\ne 0$), and two bounding tests halting with $0$ and $1$ on $\mathcal{B}$ justify ideal delivery prior to $\mathcal{B}$.

\lead{Game 3: Folding-mask DDH step}
One DDH transition replaces every freely masked pair in honest row folds and every terminal pair $(K_4,K_2)$ with uniform points. Given $(G,B,H,F)$ with $B=bG$, set $J_b=H+tG$ for a random shift $t$ ensuring $J_b\ne 0$. For each known offset $P$, output $(U,\, P+aF+cH+tU)$ with $U=aB+cG$ for fresh independent $a,c\in\F$. On $F=bH$, the pair follows $(rG,P+rJ_b)$; on $F\ne bH$, $a(F-bH)$ renders the second component uniform given $U$.

\lead{Proof of Lemma~\ref{lem:stmt_sim} (Statement-Only Proof Simulation)}
\emph{Construction and algebraic validity on arbitrary statements.}
Given public inputs only, $\mathsf{SimProof}$ pre-samples the challenges $(e,x,\beta,\nu)$, the 48 draw indices (hitting $s'\le 48$ distinct positions $\{i_a\}_{a<s'}$), and uniform folding round pairs. It samples uniform $(z,r_z,r_b)\in\F^W\times\F\times\F$ and uniform $(K_2,K_4)\in\GG^2$, and computes $K_0=\ip{z}{E}+r_zG-eD$, $K_1=\Phi(z,e)+r_bJ_b-eK_2-e^2C$, and $K_3=r_bG-eK_4-e^2A$ (or $A_0=\Lambda(z)-eP$ for standalone linear proofs). Every equation in~\eqref{eq:terminal} holds algebraically for \emph{arbitrary} public points $(D,C,A,P)$. For stripe-compressed edit proofs, computing $s_0,\ldots,s_3,z_{\rm tail},C_b^{\rm st},\{(O(k),V(k))\},d(x)$ deterministically from $(z,r_z,e,x)$ satisfies Appendix~\ref{app:stripe} checks (a)--(f) identically for any $(D,C,A)$. For RS-Merkle encoding, $\mathsf{SimProof}$ samples uniform data-block commitments $\{B_{j,h}\}_{j<\ell,h<b_{\rm enc}}$ and uniform block-response blinds $\{\rho_h\}_{h<b_{\rm enc}}$, sets $B_{a,h}=\Com(z_h,\rho_h)-e\sum_j\pi_j B_{j,h}$ and $\rho=\sum_h\beta^h\rho_h$ (applying the Lagrange weights $L_b(x)$ across stripe blocks in edit proofs), draws $s'$ uniform opened evaluations $\{Y_{i_a}\}_{a<s'}\in(\F^{c+1})^{s'}$, draws the first $48-s'$ blinding-block commitments normally, and solves the invertible $s'\times s'$ Vandermonde-diagonal system in $\GG$ for the final $s'$ blinding-block commitments so~\eqref{eq:samples} holds at all $s'$ points. It then hashes only the $s'$ opened leaves (with fresh salts) together with uniform boundary digests on maximal omitted subtrees to obtain the Merkle root, and finally programs the random-oracle draw, folding/stripe, terminal, sample, and linking addresses on that fixed prefix before emitting any bytes. Thus~\eqref{eq:terminal}--\eqref{eq:link} and Appendix~\ref{app:stripe} hold identically on any public statement.

\emph{Lazy-sampling order and joint-distribution bijection on true statements.}
In the real post-DDH execution, let $\mathsf{Bad}_{\rm RO}$ be the event that the adversary previously queried the random oracle on any address programmed by $\mathsf{SimProof}$—covering draw indices, folding/stripe challenges, terminal challenge $e$, sample challenge $\nu$, and linking challenge $\beta$—before that proof frame is emitted. Because every such programmed address absorbs freshly sampled uniform group commitments or Merkle roots fixed inside the current frame (carrying min-entropy at least $\log_2 p$), each programmed address collides with the prior query table with probability at most $(U+1)/(p-1)$, and summing across all frames and proof encodings yields the $128(H_f+S_f+1)(U+1)/(p-1)$ pre-programming term in Appendix~\ref{app:stat}. Outside $\mathsf{Bad}_{\rm RO}$, each draw, folding/stripe, terminal, sample, and linking query in the real execution accesses an unqueried random-oracle address for the first time, returning independent uniform outputs by lazy sampling; swapping the sampling order—drawing those uniform challenges first and programming the fresh addresses after constructing commitments and Merkle root—therefore alters the interactive view only if $\mathsf{Bad}_{\rm RO}$ occurs. Fix any true statement with valid witness rows $\{(v_j,r_j)\}_{j<\ell}$ ($D=\ip{v}{E}+r_v G$ where $v=\sum_j\pi_j v_j$, $r_v=\sum_j\pi_j r_j$) and fixed pre-sampled challenges conditioned on $\neg\mathsf{Bad}_{\rm RO}$. Compare the real post-DDH folding-mask random tape—comprising $(a,r_a)$, data-block blinds $\{r^{\rm enc}_{j,h}\}$, mask-block blinds $\{r^{\rm enc}_{a,h}\}$, 48 blinding-block vectors and blinds $\{(u^{\rm bl}_t,r^{\rm bl}_t)\}_{t<48}$, scalar $r_b$, post-DDH uniform $(K_2,K_4)$, opened leaf salts, and omitted-subtree digests—against the simulated random tape via four composed bijections:
(1)~the shift $(a,r_a)\mapsto(z,r_z)=(a+ev,\,r_a+er_v)$ is a bijection on $\F^W\times\F$ under which $K_0=\ip{a}{E}+r_aG=\ip{z}{E}+r_zG-eD$ and $K_1,K_3$ match~\eqref{eq:terminal} identically (and for stripe-compressed edit proofs, Lemma~\ref{lem:stripe_zk} extends this bijection deterministically to all stripe messages);
(2)~holding $\{r^{\rm enc}_{j,h}\}$ uniform yields uniform mutually independent data-block commitments $B_{j,h}=\Com(u_{j,h},r^{\rm enc}_{j,h})$ via the discrete-log bijection $r^{\rm enc}_{j,h}\mapsto B_{j,h}$;
(3)~conditioned on $\{r^{\rm enc}_{j,h}\}$, the affine shift $r^{\rm enc}_{a,h}\mapsto \rho_h=r^{\rm enc}_{a,h}+e\sum_j\pi_j r^{\rm enc}_{j,h}$ is a bijection on $\F^{b_{\rm enc}}$ under which $B_{a,h}=\Com(u_{a,h},r^{\rm enc}_{a,h})=\Com(z_h,\rho_h)-e\sum_j\pi_j B_{j,h}$ and the linking blind equals $\rho=\sum_h\beta^h\rho_h$ (with $L_b(x)$ weights in edit proofs); and
(4)~conditioned on all data, mask, and first $48-s'$ blinding blocks, evaluating the degree-$(k-1)$ RS polynomial at the $s'$ distinct nonzero subgroup points $\{x_a\}_{a<s'}$ defines a Vandermonde matrix $V_{a,b}=x_a^{k-s'+b}$ with $\det V=(\prod_a x_a^{k-s'})\prod_{a<b}(x_b-x_a)\ne 0$, hence an invertible linear bijection mapping the final $s'$ uniform blinding blocks $(u^{\rm bl}_t,r^{\rm bl}_t)$ onto the $s'$ opened evaluations $\{Y_{i_a}\}_{a<s'}$ (uniquely fixing the final $s'$ block commitments via $\Com$, while unopened evaluations never enter the view and maximal omitted subtrees have uniform digests in the random-oracle model).
Composing (1)--(4) proves identical conditional joint distributions given $\neg\mathsf{Bad}_{\rm RO}$—jointly over $(K_0,\ldots,K_4,$ $\{B_{j,h}\},$ $\{B_{a,h}\},$ $\{B_t^{\rm bl}\},$ $\{Y_{i_a}\},$ Merkle paths, $z,r_z,r_b,\rho)$ and stripe messages—yielding $\Delta(\mathsf{View}_{\rm hyb},\mathsf{View}_{\rm sim})\le\Pr[\mathsf{Bad}_{\rm RO}]$.\hfill$\square$

\subsection{Games 4.0--4.\texorpdfstring{$n$}{n} and Proof of Lemma~\ref{lem:incidence}}\label{sec:columns}
\emph{Session-wide product table, base setup, and exact sampling domains.}
Before entering $\mathbf{Game\ 4}$, when $i\in\{0,1\}$ and the requester is corrupted, $(x_j,a_j,i_j)$ are extracted by $\mathcal{E}$, so $x_j(C_k-\bar C_k)$ in~\eqref{eq:rewrite} uses known $x_j$; when $i=\mathrm{pub}$, replacing each honest $C_k=r_kG+\sum_l M_{kl}H_l$ by $\hat r_k G$ (and $\bar C_k$ by $\hat{\bar r}_k G$) incurs zero distinguishing advantage and rewrites $x_j(C_k-\bar C_k)$ as $(\hat r_k-\hat{\bar r}_k)Q_j$, while keeping $(\alpha,\gamma,\{z_k\})$ as known scalars throughout $\mathbf{Game\ 4}$.

To maintain consistency across adaptive multi-epoch reuse (such as unrefreshed snapshot rows and reverse unmasking), each hybrid reduction maintains a memoized session-wide product table $\mathcal{T}[\ell,f,\mathrm{ver}]$, indexed by left-key instance $\ell$, right-base identifier $f$, and snapshot refresh version $\mathrm{ver}$ (for per-slot keys $x_j,y_j,s_{ki}$ or static $\gamma$, $\mathrm{ver}$ is unique to the slot or session). Each entry $\mathcal{T}[\ell,f,\mathrm{ver}]$ is populated lazily \emph{once} on first use, and every subsequent reference to that key-base pair across epochs and messages reads the stored entry; only a scheduled row refresh mints a fresh key instance and version $\mathrm{ver}'$. Because entries are allocated strictly on demand as messages are produced, the reduction operates identically under adaptive environment updates and arbitrary early aborts at any round.

In step $c\in\{0,\ldots,n-1\}$, given DDH instance $(G,B,H,F)$ ($B=bG$), the reduction populates $\mathcal{T}[\ell,f,\mathrm{ver}]$ for untargeted columns $c'<c$ with fresh independent uniform group elements (matching earlier hybrids), sets untargeted bases $H_{c'}=s_{H,c'}G$ and $T_{c'}=s_{T,c'}G$ for $c'>c$ (and $H_*=s_*G$ when $c<n-1$) using known nonzero discrete logs $s_{H,c'},s_{T,c'},s_*\in\F^*$ (so $\mathcal{T}[\ell,R_{c'},\mathrm{ver}]=s_{c'}X_\ell$), and embeds $H_c=H+t_{H,c}G$, $T_c=H+t_{T,c}G$ (plus $H_*=H+t_*G$ when $c=n-1,i=0$) with fresh uniform shifts (rejecting zero bases). Every embedded left key $\ell$ in step $c$ is nonzero in the protocol, so the reduction samples independent $(a_\ell,c_\ell)\in\F^2$ rejecting $X_\ell=a_\ell B+c_\ell G=0$ (incurring the standard uniform-branch factor $p/(p-1)$) and sets the unique targeted entry via
\begin{equation}
\begin{aligned}
 \mathcal{T}[\ell,R_{f(\ell)},\mathrm{ver}]&=Z_{\ell,f(\ell)}=a_\ell F+c_\ell H+t_{f(\ell)}X_\ell\\
       &=x_\ell R_{f(\ell)}+a_\ell(F-bH).
\end{aligned}
 \label{eq:column}
\end{equation}
Because the embedded left-key families are pairwise disjoint and each interacts with at most one base in $\{H_c,T_c,H_*\}$ at step $c$, no left key $\ell$ is evaluated at two distinct targeted bases. On $F=bH$, $Z_{\ell,f(\ell)}=x_\ell R_{f(\ell)}$ reproduces $\mathbf{Game\ 4.}c$ identically; on $F=bH+E$ ($E\ne 0$), conditioned on $\{X_\ell\}$ and nonzero $x_\ell$, the slopes $\{a_\ell\}$ remain mutually independent and uniform in $\F$ (via $c_\ell=x_\ell-a_\ell b$), making $\{a_\ell E\}_\ell$ jointly uniform and mutually independent.

In $\mathbf{Game\ 4.}n$ ($i=\mathrm{pub}$), all $D^0_{ki},D^1_{ki},A^0_{ji},A^1_{ji},B^0_{jk},B^1_{jk}$ are already uniform and independent of $(v_k,x_j,y_j)$, while $K_k^1\in\GG\setminus\{0\}$ and $V_j^1=T_{k_j}+t_j^1G,\,V_j^0=q_jT_{k_j}+t_j^0G\in\GG$ are independent uniform points whose discrete logs are unused elsewhere. Respecting exact domains: the reduction sets $K_k^1=H+t_k^KG$ rejecting zero (statistical distance at most $n/p$), sets $V_j^1=H+t_j^{V1}G$ and $V_j^0=H+t_j^{V0}G$ with unrestricted $t_j^{V1},t_j^{V0}\leftarrow\F$ (exact uniform distribution over $\GG$, zero statistical distance), samples $(a_{ki}^{(s)},c_{ki}^{(s)})\leftarrow\F^2$ directly (omitting zero-rejection) so $s_{ki}=a_{ki}^{(s)}b+c_{ki}^{(s)}$ is exactly uniform over $\F$ (zero statistical distance), and uses nonzero rejection sampling for $y_j^0,y_j^1\in\F^*$. Applying~\eqref{eq:column} to the three disjoint degree-$1$ families $\{s_{ki}\}\sqcup\{y_j^0\}\sqcup\{y_j^1\}$ replaces all $n^2+48\mathcal{R}$ products by jointly uniform, mutually independent group elements in one step.

\emph{Key-family invariant and message computability across protocol rounds.}
Across all three corruption profiles $i\in\{0,1,\mathrm{pub}\}$, the six embedded left-key families obey the session-wide degree-$1$ invariant: each snapshot key $v_k$ (versioned per row refresh) pairs only with $H_c$ in $\mathbf{Game\ 4.}c$; each query key $x_j$ (per edit slot) pairs only with $H_c$ in $\mathbf{Game\ 4.}c$; each reply key $y_j$ (per slot) pairs only with $T_c$ in $\mathbf{Game\ 4.}c$ (reusing the same $\mathcal{T}[y_j,T_k,\mathrm{ver}]$ entry in sparse replies and reverse unmasking) and, when $i=\mathrm{pub}$, with its unique $V_j^1$ or $V_j^0$ in $\mathbf{Game\ 4.}n$; each tag key $z_k$ (versioned per refresh, embedded only when $i=0$) pairs only with $H_c$ in $\mathbf{Game\ 4.}c$; the static authentication key $\gamma$ (embedded only when $i=0$) pairs only with $H_*$ in $\mathbf{Game\ 4.}(n-1)$; and each zero-allowing registration scalar $s_{ki}\in\F$ (embedded only when $i=\mathrm{pub}$) pairs only with $K_k^1$ in $\mathbf{Game\ 4.}n$.
Every honest message in $\mathbf{Game\ 4.}c$ ($c<n$) and $\mathbf{Game\ 4.}n$ is computable from $\{X_\ell\}$, the memoized table $\mathcal{T}[\ell,f,\mathrm{ver}]$ in~\eqref{eq:column}, and known/extracted scalars (with all honest proofs simulated from public statements via Lemma~\ref{lem:stmt_sim}):
(1)~\emph{Registration products} $(L_{ki},B^{\rm reg}_{ki})$: when $i=0$, $\A$ sends them and $\B$ obtains $J^{(0)}$ from $\mathcal{F}_{\mathrm{buPSI}}$; when $i=1$, $\mathcal{E}$ extracts $\B$'s $v_k^1$, so $B^{\rm reg}_{ki}=v_k^1 L_{ki}+J^{(0)}[kn+i]G$ uses known $v_k^1$; when $i=\mathrm{pub}$, $s_{ki}$ is a known scalar in steps $c<n$ (giving $B^{\rm reg}_{ki}=s_{ki}K_k^1+X_{ki}D^1_{ki}$ directly), and in step $n$ the reduction outputs $L_{ki}=X_{ki}^{(s)}+X_{ki}H_i$ and $B^{\rm reg}_{ki}=Z_{ki,K_k^1}+X_{ki}D^1_{ki}$.
(2)~\emph{Snapshot ciphertexts} $D_{ki}=v_kH_i+\bar M_{ki}G$: uniform for $i<c$, $Z_{v_k,H_c}+\bar M_{ki}G$ for $i=c$, and $s_{H,i}X_{v_k}+\bar M_{ki}G$ for $i>c$.
(3)~\emph{Queries} $(U_j,Q_j,A_{ji})$: $U_j=H_{i_j}+a_jG$ (known $a_j$), $Q_j=X_{x_j}$, and $A_{ji}$ is uniform ($i<c$), $Z_{x_j,H_c}+[c=i_j]G$ ($i=c$), or $s_{H,i}X_{x_j}+[i=i_j]G$ ($i>c$).
(4)~\emph{Rewritten sparse replies} $B_{jk}$ in~\eqref{eq:rewrite}: $x_j(C_k-\bar C_k)$ uses extracted $x_j$ when the requester is corrupted, or known $(\hat r_k-\hat{\bar r}_k)Q_j$ when $i=\mathrm{pub}$; $a_jK_k$ uses known/extracted $a_j$; and $y_jT_k$ is uniform ($k<c$), $Z_{y_j,T_c}$ ($k=c$), or $s_{T,k}X_{y_j}$ ($k>c$).
(5)~\emph{Reverse unmasking} $L_j=y_j^0 V_j^1$: when $i=1$ or $i=\mathrm{pub}$ ($c<n$), $(k_j,t_j^1)$ are extracted or known, so $L_j=(y_j^0T_{k_j})+t_j^1Y_j^{0*}$ reuses the exact $y_j^0T_{k_j}$ term from~(4); in $\mathbf{Game\ 4.}n$ ($i=\mathrm{pub}$), $L_j=Z_{j,V_j^1}$.
(6)~\emph{Forward outputs} $O_j=q_jY^-[kn+i]G+y_j^1 V_j^0$: when $i=0$, $\A$ sends $O_j$; when $i=1$, $\mathcal{E}$ extracts $\B$'s $y_j^1$ so $y_j^1V_j^0$ uses known $y_j^1$; when $i=\mathrm{pub}$, $t_j^0$ is known in steps $c<n$ (giving $q_j(y_j^1T_{k_j})+t_j^0Y_j^{1*}$) and $O_j=q_jY^-[kn+i]G+Z_{j,V_j^0}$ in step $n$.
(7)~\emph{Hidden-cell tags} $E_{ki}=\alpha D_{ki}+z_kH_i$: when $i=0$, $\alpha$ is known to the reduction, $D_{ki}$ is taken from~(2), and $z_kH_i$ is uniform ($i<c$), $Z_{z_k,H_c}$ ($i=c$), or $s_{H,i}X_{z_k}$ ($i>c$); when $i=\mathrm{pub}$, $(\alpha,\gamma,\{z_k\})$ are known scalars throughout $\mathbf{Game\ 4}$, so $W,\Gamma,Z_k,E_{ki}$ are computed directly.
(8)~\emph{Final receipt} $\Theta$: when $i=0$, $\mathbf{Game\ 2}$ already reduced receiver validation to~\eqref{eq:honesttheta}--\eqref{eq:exception} ($\Theta\stackrel{?}{=}\Theta_0+\alpha L_{\rm err}$), which uses solely known $\alpha$, extracted $(q_j,u_j,w_j,\widetilde b_k)$, and public points $(E_{ki},W,\Gamma,Z_k,P_j,D_{ki})$—requiring only public points $W,\Gamma,Z_k$ in place of scalar $z_k$ or $\gamma$—and Round~8's receipt proof is generated by Lemma~\ref{lem:stmt_sim}; when $i=\mathrm{pub}$, $\Theta=\alpha P+\gamma R+\sum_k z_k A_k^*$ is computed directly from the known scalars $(\alpha,\gamma,\{z_k\})$.\hfill$\square$

\subsection{Game 5: Explicit Simulator Constructions}\label{sec:sim}
\lead{Corrupted Sender ($\mathcal{S}_0$)}
Within the post-$\mathbf{Game\ 3}$ and $\mathbf{Game\ 4.}(n-1)$ hybrid, $\Pr[\mathcal{B}]\le 1/(p-1)$ by the four-condition history argument in Section~\ref{sec:proof_overview}, allowing both bounding tests to reject $L_{\rm err}\ne 0$ outright. $\mathcal{S}_0$ extracts $\A$'s table and revisions online at Round~2, generates uniform receiver messages across all rounds while preserving unrefreshed cache entries, checks public proofs plus $L_{\rm err}=0$ and $\Theta=\Theta_0$ at Round~7, simulates all honest proofs via Lemma~\ref{lem:stmt_sim}, and emits a simulated Round~8 receipt authorizing ideal delivery.

\lead{Corrupted Receiver ($\mathcal{S}_1$)}
After $\mathbf{Game\ 4.}(n-1)$, $\mathcal{S}_1$ sends uniform sender commitments, ciphertexts, queries, and replies, extracting $\B$'s table, keys, and edits at registration and Round~3. At registration, $\mathcal{S}_1$ queries $\mathcal{F}_{\mathrm{buPSI}}$ immediately before Round~5 to obtain $J^{(0)}$, samples uniform $L_{ki}$, and sets $B^{\rm reg}_{ki}=v^1_kL_{ki}+J^{(0)}[kn+i]G$. On updates, $\mathcal{S}_1$ queries $\mathcal{F}_{\mathrm{buPSI}}$ after verifying Round~6 to obtain $J'$, sets each reverse unmasking point via
\begin{equation}
 L_j=D^0_{ki}+B^0_{jk}+a_jK^0_k-x_j(C^0_k-\bar C^0_k)
                         +t_jY^{0*}_j-J'[kn+i]G ,
 \label{eq:unlock}
\end{equation}
and forms forward outputs by sampling uniform $V_j$ and setting $O_j=y^1_jV_j+h_jG$, where $\{h_j\}$ is a uniform permutation of the labels in $Y^-\cap(J\triangle J')$ padded to length $m$ with zeros (matching the real distribution by Lemma~\ref{lem:split}). The points $P_j$, $R_j$, and $A_k^*$ are uniform by their independent blinds, $\Theta$ is computed from~\eqref{eq:receipt} using $\B$'s extracted keys, and all honest sender proofs are generated via Lemma~\ref{lem:stmt_sim}.

\lead{Public Observer ($\mathcal{S}_{\mathrm{pub}}$)}
After $\mathbf{Game\ 4.}n$, $\mathcal{S}_{\mathrm{pub}}$ keeps honestly sampled authentication keys $(\alpha,\gamma,\{z_k\})$, samples uniform $P_j,R_j,A_k^*$ (matching their fresh independent blinds $u_j,w_j,b_k$), computes $\Theta$ algebraically from~\eqref{eq:receipt}, and generates every proof via Lemma~\ref{lem:stmt_sim}. By Lemma~\ref{lem:incidence}, the resulting transcript is generated solely from public parameters and fresh simulator randomness—preserving all algebraic correlations among authentication keys, tags, receipts, commitments, and cached snapshot entries—so its joint distribution is independent of $(X,Y,J)$. This establishes computational indistinguishability $\mathsf{Real}\approx_c\mathsf{Ideal}$ (unconditioned on non-abort) for every transcript prefix up to any stopping point $(t_{\rm stop},r_{\rm stop})$—whether ending at a certified Round~8 epoch, an unfinalized partial epoch ($r_{\rm stop}<8$), or a registration abort ($t_{\rm stop}=0$)—because both honest parties abort internally only on bounded rejection-sampling or random-oracle collision events whose total probability is bounded by $S_{\mathrm{pub}}$ in~\eqref{eq:stat}. Summing the $n+1+[i=\mathrm{pub}]$ DDH transitions (one folding-mask step, $n$ column steps, and $\mathbf{Game\ 4.}n$ for $i=\mathrm{pub}$) together with the statistical and computational bounds completes~\eqref{eq:theorem}.\hfill$\square$

\section{Concrete Statistical Error Bounds and Extraction Complexity}\label{app:budget}
The concrete security evaluation in this appendix instantiates the canonical profile $N=2^{20}$ ($n=1{,}024$), $m=32$, $s=2$, and the Pallas scalar field of prime order
\[
 p=2^{254}+45560315531506369815346746415080538113 .
\]
(For the additional multi-scale performance instances $N\in\{2^{16},2^{18},2^{22}\}$ in Section~\ref{sec:window}, the protocol structure is identical and each RS-Merkle domain depth $d$ is scaled so $(k-1)/2^d<1/24$, preserving $\theta<2^{-211}$, while the full numerical error-budget evaluation below applies specifically to the canonical $N=2^{20},m=32,s=2$ deployment profile.) Table~\ref{tab:enc} lists the Reed--Solomon commitment encoding parameters across registration and update proofs at $N=2^{20}$. Writing $P(k)=33k$ for $k<256$ and $P(k)=32k+\lceil k/8\rceil$ otherwise, each encoding contributes $P(k)+40+48\bigl(32(c+1)+40(d+1)\bigr)+32$ bytes (including root and response blind).

\begin{table*}[t]
\centering\footnotesize
\caption{Reed--Solomon commitment encoding parameters per proof instance.}
\label{tab:enc}
\begin{tabular*}{\linewidth}{@{\extracolsep{\fill}}lrrrrrrr@{}}
\toprule
Relation & Count & $\ell$ & $w_0$ & $c$ & $d$ & $k$ & Bytes each \\
\midrule
\multicolumn{8}{@{}l}{\textit{Registration}}\\
Table & 2 & 1,024 & 1,025 & 257 & 17 & 4,148 & 564,175 \\
Encryption & 2 & 1 & 2,049 & 10 & 14 & 458 & 60,482 \\
Authentication & 1 & 1 & 1,026 & 8 & 13 & 306 & 50,607 \\
Intersection products & 1 & 1 & 1,050,624 & 512 & 17 & 4,152 & 955,983 \\
\midrule
\multicolumn{8}{@{}l}{\textit{Update}}\\
Row refresh & 2 & 1 & 1,027 & 8 & 13 & 306 & 50,607 \\
Fresh tags & 1 & 1 & 4 & 1 & 11 & 56 & 28,032 \\
Edit and query & 2 & 32 & 7,338 & 64 & 17 & 3,843 & 257,929 \\
Reverse answers & 1 & 1 & 1,042 & 8 & 13 & 310 & 50,735 \\
Forward answers & 1 & 1 & 1,058 & 8 & 13 & 314 & 50,864 \\
Forward selection & 1 & 1 & 3,108 & 12 & 14 & 566 & 67,023 \\
Reverse selection & 1 & 1 & 1,026 & 8 & 13 & 306 & 50,607 \\
Unmasking & 1 & 1 & 16 & 1 & 11 & 80 & 28,824 \\
Receipt & 1 & 1 & 1,026 & 8 & 13 & 306 & 50,607 \\
\bottomrule
\end{tabular*}
\end{table*}

\subsection{Concrete Statistical Error Bounds}\label{app:stat}
Consider sessions of at most $\mathcal{R}=2^{32}-1$ updates, $2^{64}$ logical calls per frozen batch, and $T=2^{72}$ total raw oracle calls, with $U=64T$ bounding the expanded query table across games. Write $H_f=5+8\mathcal{R}$ (frames), $S_f=6+11\mathcal{R}$ (proof encodings), $h=n+1+[i=\mathrm{pub}]$ (DDH transitions), and define
\begin{gather*}
 \theta=\max_{\text{Table~\ref{tab:enc}}}\left(\frac{k-1}{2^d}\right)^{48},\\
 \delta_s=\left(\frac{3}{4}\right)^{1024}+\left(\frac{7}{8}\right)^{4096}+2^{-1024}.
\end{gather*}
The conservative concrete statistical error bound for view $i\in\{0,1,\mathrm{pub}\}$ is
\begin{align}
 S_i={}&U\theta+\frac{1024(U+1)^2}{2^{320}}
    +\frac{1024\cdot233{,}000(U+1)}{p-1}\nonumber\\
 &+\frac{128(H_f+S_f+1)(U+1)}{p-1}
    +[i=0]\frac{31U+1}{p-1}\label{eq:stat}\\
 &+[i\ne\mathrm{pub}]\frac{1}{p}
    +[i=\mathrm{pub}]\frac{n+48\mathcal{R}}{p}\nonumber\\
 &+64(h+2)(U+1)\delta_s .\nonumber
\end{align}
Each term in~\eqref{eq:stat} maps directly to the lemmas of Sections~\ref{sec:sl}--\ref{sec:security}:
(1)~$U\theta$ unions the sampling error of Lemma~\ref{lem:recovery} over all $U$ candidate prefixes ($\theta<2^{-211}$ across Table~\ref{tab:enc});
(2)~$1024(U+1)^2/2^{320}$ conservatively covers all 320-bit Merkle-node collisions, late hits, and omitted-subtree guesses across all frames;
(3)~$1024\cdot 233{,}000(U+1)/(p-1)$ unions every polynomial vanishing event across all proof families—including the degree-$232{,}736$ edit gate aggregation (Lemma~\ref{lem:edit_legal}), the $(4\log_2\ell+3)/p$ folding errors (Lemma~\ref{lem:fold_sound}, at most $43/p$ for $\ell=1{,}024$), the $(b_{\rm enc}-1)/p$ and $(b_{\rm resp}+8)/p$ response-linking terms (Lemmas~\ref{lem:resp} and~\ref{lem:stripe_sound}), the degree-$(3m+n)$ selection and degree-$(n-1)$ linear proof batching terms (Lemma~\ref{lem:cross_stage}), and the $47/p$ sample-check term (Lemma~\ref{lem:recovery});
(4)~$128(H_f+S_f+1)(U+1)/(p-1)$ bounds random-oracle pre-programming collisions in Lemma~\ref{lem:stmt_sim};
(5)~$[i=0](31U+1)/(p-1)$ bounds the degree-$(m-1)=31$ hidden-cell batching polynomial and the single exceptional acceptance $L_{\rm err}\ne 0$ in~\eqref{eq:exception};
(6)~$[i\ne\mathrm{pub}]/p$ bounds the hidden-slope vanishing event in the joint discrete-log binding reduction (Lemma~\ref{lem:history}), while $[i=\mathrm{pub}](n+48\mathcal{R})/p$ conservatively upper-bounds the $n/p$ zero-rejection distance for $K_k^1$ in $\mathbf{Game\ 4.}n$ (Lemma~\ref{lem:incidence}); and
(7)~$64(h+2)(U+1)\delta_s$ bounds finite rejection-sampling caps (1,024 scalar trials, 4,096 base trials) across all hybrids.
For the randomized batched verifier in Section~\ref{sec:impl}, the extra session-level soundness term $(6+11\mathcal{R})N/p$ evaluates to $2^{-227.6}$ at $\mathcal{R}=7$, $2^{-221.5}$ at $\mathcal{R}=512$, and $2^{-198.5}<2^{-198}$ at $\mathcal{R}=2^{32}-1$, adding negligibly to $S_i$.

Exact rational evaluation for the canonical $N=2^{20}$ profile yields $\max_i \log_2 S_i \approx -146.74$ at $\mathcal{R}=7$ updates, $-146.73$ at $\mathcal{R}=512$ updates, and $-132.75$ at $\mathcal{R}=2^{32}-1$ updates. End-to-end concrete security in Theorem~\ref{thm:active} combines three distinct layers: (a)~the underlying computational hardness of DL and DDH on the 255-bit Pallas curve ($\approx 127$-bit generic group security) and SHA-384 collision resistance; (b)~the statistical proof and simulation error $S_i<2^{-132}$; and (c)~the multiplicative single-run DDH reduction loss $\log_2(n+1)\approx 10.0$ bits at $n=1{,}024$ ($\log_2(n+2)\approx 10.0$ bits for $i=\mathrm{pub}$). Appendix~\ref{app:majority} trades additional independent restarts ($\tau_+=z_+(\tau_*+\tau_{\rm fresh})+O(h^2)$) to reduce this DDH factor from $n+1$ to a constant $4$ when environments are restartable.

\subsection{Worst-Case Reduction Time}\label{app:time}
Let $\tau_A$ denote the running time of the environment and adversary, $\tau_0$ cover protocol execution, simulation, verification, and base embedding, $B_{\rm in}$ count total bytes processed in the oracle table, and $N_{\rm idx}$ count tree lookups during recovery. Maintaining a byte trie and balanced index gives
\begin{equation}
\begin{aligned}
 \tau_*={}&\tau_A+\tau_0+O\big(B_{\rm in}+(U+N_{\rm idx})\log(U+1)\big)\\
         &+\sum_{\rm recovered}\operatorname{Cost}(d,k,c),
\end{aligned}
 \label{eq:time}
\end{equation}
with at most $3+5\mathcal{R}$ recoveries for corrupted $\A$ and $3+6\mathcal{R}$ for corrupted $\B$. Each deterministic recovery performs at most $W_G=D_c d/2+(D_c+2k)(c+1)$ group scalar multiplications, $W_F=2\bigl(10k^2+256k+64(c+1)D_c(d+1)+8192\bigr)$ field operations, and $W_{\rm idx}=2D_c-1$ node lookups, while programming $s'\le 48$ distinct openings adds $O(s'k+(s')^3)$ operations.

\section{Majority-Vote Reduction with a Constant DDH Factor}\label{app:majority}
When the environment and distinguisher can be restarted with independent randomness, the $h=n+1+[i=\mathrm{pub}]$ DDH factor in~\eqref{eq:theorem} can be reduced to a constant at the cost of increased reduction running time. Let $\Delta$ be the sum of the $h$ signed DDH hybrid differences. Each repetition independently randomizes $(G,B,H,F)$ into $(G,\, aB+cG,\, uH+vG,\, auF+avB+cuH+cvG)$ for uniform nonzero $a,u$ and uniform $c,v$, multiplying any DDH discrepancy by $au$ while preserving valid tuples. Sampling a random hybrid index and flipping a fair coin—running the randomized tuple on heads and a fresh valid tuple with complemented output on tails—yields acceptance probability $1/2$ on a valid tuple and $1/2+\Delta/(2h)$ otherwise.

Setting $r=h^2$ and $M_r(x)=\Pr[\operatorname{Bin}(2r+1,x)>r]$, the derivative $M'_r(x)=(2r+1)\binom{2r}{r}x^r(1-x)^r$ satisfies $\frac{d}{dt}M_r(\frac{1}{2}+\frac{t}{2h})\ge\frac{1}{2}(1-t^2)$ for $0\le t\le 1$, giving a gap of at least $\min(1,|\Delta|)/3$. Over $z_+=2h^2+1$ independent runs ($\tau_+=z_+(\tau_*+\tau_{\rm fresh})+O(h^2)$), the DDH term in~\eqref{eq:theorem} becomes $4\Adv_{\rm DDH}(\tau_+)+4z_+\cdot 64(U+1)\delta_s$. Theorem~\ref{thm:active} retains the single-run reduction because interactive environments execute once.

\section{Stripe-Compressed Edit Proof System}\label{app:stripe}
To reduce the transmitted terminal response in edit proofs ($W=7n+169=7{,}337$ scalars plus row blind $r_z$, total width $w_0=7{,}338$, $b_{\rm enc}=\lceil 7{,}338/64\rceil=115$ encoded blocks per row), \crd{} compresses the first $X=7n=7{,}168$ coordinates into $S=4$ interleaved stripes of length $L_s=X/S=1{,}792$ ($28$ encoding blocks of width $c=64$ per stripe), while keeping the shared tail $z_{\rm tail}=z[X..W]$ ($169$ scalars) and $r_z$ uncompressed ($3$ tail blocks, giving $b_{\rm resp}=28+3=31$ blocks on the compressed response).

Table~\ref{tab:witness} specifies the exact 7,338-coordinate edit witness layout for the canonical profile $n=1{,}024, m=32$ (for general legal parameters satisfying $m\mid n$ and $16\mid n$, the tail width generalizes to $9+2m+n/16+n/m$ plus the row blind $r_z$, with stripe length $L_s=7n/4$). Every cross-slot and scalar variable—including query keys, signs, labels, pairwise distinctness witnesses, transition blind adjustments, and receipt blinds—resides in $z_{\rm tail}$. Every quadratic gate in $Q$ involving stripe coordinates is either a coordinate-wise product ($u[U+i](u[U+i]-h)$, $u[D+i](u[D+i]-h)$, $u[U+i]u[\mathrm{ROW}+i]$) or a product of one stripe coordinate with one tail variable ($u[S+i]h - u[\mathrm{SIGN}]u[D+i]$, $u[FD+i]h - u[\mathrm{TAG}]u[D+i]$, $u[XF+i]h - u[X]u[FD+i]$, $u[RF+i]h - u[R]u[FD+i]$). Because no gate multiplies two coordinates from distinct stripes, both $Q(\cdot,e)-q_0$ and $\Lambda(\cdot)-\Lambda(\mathrm{fixed})$ decompose additively across the four stripes.

\begin{table*}[t]
\centering\footnotesize
\setlength{\tabcolsep}{3.5pt}
\caption{Exact edit-proof witness layout ($w_0=7{,}338$ at $n=1{,}024, m=32$; $b_{\rm enc}=115$, $b_{\rm resp}=31$).}
\label{tab:witness}
\begin{tabular*}{\linewidth}{@{\extracolsep{\fill}}lrrll@{}}
\toprule
Segment & Indices & Width & Layout & Enforced Relations (Section~\ref{sec:relations}) \\
\midrule
$U, D$ & $[0..2n)$ & $2{,}048$ & Stripe & One-hot column/row selectors $h_j, d_j$, query $U_j$ \\
$S$ & $[2n..3n)$ & $1{,}024$ & Stripe & Signed selector $S_{jk}=\sigma_j d_{jk}$, transition~\eqref{eq:transition} \\
$FD, XF, RF$ & $[3n..6n)$ & $3{,}072$ & Stripe & Projected selection terms $F_{jk}, x_jF_{jk}, a_jF_{jk}$~\eqref{eq:proj} \\
$\mathrm{ROW}$ & $[6n..7n)$ & $1{,}024$ & Stripe & Pre-edit row bits $m_j$ for~\eqref{eq:prior}--\eqref{eq:legal} \\
\midrule
$x, r, \sigma, q, t$ & $[7n..7n+5)$ & $5$ & Tail & Query keys/blinds, sign $\sigma_j$, label $q_j$, selector blind $t_j$ \\
$\mathrm{COPY},\mathrm{INV}$ & $[7n+5..7n+69)$ & $64$ & Tail & Label copies and distinctness inverses $(q_j-q_l)\eta_{jl}=1$ \\
$\mathrm{LAM}$ & $[7n+69..7n+133)$ & $64$ & Tail & Row-blind adjustments $\ell_k$ in~\eqref{eq:transition} ($n/16$ slots) \\
$r_b, r_{\rm sh}, u, w, b$ & $[7n+133..W)$ & $36$ & Tail & Pre-edit blind $\rho_j$, projection blind, receipt blinds ($n/m$ slots) \\
$r_z$ & $W$ & $1$ & Tail & Folded row-commitment opening blind \\
\bottomrule
\end{tabular*}
\end{table*}

\subsection{Protocol Specification}\label{app:stripe_prot}
Let $L_0(x),\ldots,L_3(x)$ denote the degree-3 Lagrange basis polynomials over nodes $\{0,1,2,3\}$. Given the folded terminal response $z\in\F^W$ with opening blind $r_z$, auxiliary scalar $r_b$, folded opening target $\mathrm{open}=K_0+eD-r_zG$, and folded relation target $\mathrm{goal}=K_1+eK_2+e^2C-r_bJ_b$:

\lead{1. Rearrangement and Tail Publication}
Before encoding in Section~\ref{sec:encoding}, each edit row and its terminal mask row are stored in stripe-major order: the $S=4$ stripes $s_b\in\F^{L_s}$ ($b\in\{0,1,2,3\}$) where $s_b[\ell\cdot(n/4)+i]=z[\ell n + 4i + b]$ for $\ell\in\{0,\ldots,6\}$ and $i\in\{0,\ldots,n/4-1\}$, followed by $z_{\rm tail}$ and $r_z$. After receiving $e$, the prover publishes $r_z$, $r_b$, and $z_{\rm tail}\in\F^{W-X}$. Both parties form the tail-only vector $\mathrm{fixed}=(0^X\Vert z_{\rm tail})$, scalar $q_0=Q(\mathrm{fixed},e)$, and point $C_{\rm tail}=\ip{z_{\rm tail}}{E[X..W]}$.

\lead{2. Stripe Polynomials and Evaluation Points}
Define the interpolated stripe vector $d(x)=\sum_{b=0}^3 L_b(x)s_b\in\F^{L_s}$. For any $x\in\F$ and $d\in\F^{L_s}$, define the embedded vector $\mathrm{joined}(x,d)\in\F^W$ matching $z_{\rm tail}$ on $[X..W]$ and placing $L_b(x)\,d[\ell(n/4)+i]$ at position $\ell n+4i+b$, together with the single-stripe embedding $\mathrm{col}_b(d)$ placing $d[\ell(n/4)+i]$ at $\ell n+4i+b$ (zero on other stripes, $z_{\rm tail}$ on $[X..W]$). Define the opening and relation polynomials:
\begin{align}
 O(x)&=\ip{\mathrm{joined}(x,d(x))}{E},\label{eq:stripe_o}\\
 V(x)&=\left(q_0+\sum_{b=0}^3 L_b(x)\bigl(Q(\mathrm{col}_b(d(x)),e)-q_0\bigr)\right)G\nonumber\\
     &\qquad + e\,\Lambda\bigl(\mathrm{joined}(x,d(x))\bigr).\label{eq:stripe_v}
\end{align}
Because $d(x)$ and $L_b(x)$ each have degree at most $3$, $\mathrm{joined}(x,d(x))$ has degree at most $6$ and $O(x)$ has degree at most $6$. Because $Q$ is quadratic in $d(x)$ multiplied by $L_b(x)$, $V(x)$ has degree at most $9$. At each node $b\in\{0,1,2,3\}$, $L_b(b)=1$ and $L_{b'}(b)=0$ ($b'\ne b$), so $d(b)=s_b$ and $\mathrm{joined}(b,s_b)=\mathrm{col}_b(s_b)$.

\lead{3. Prover Messages, Challenge, and Response}
The prover publishes the four stripe commitments $C_b^{\rm st}=\ip{s_b}{E[0..L_s]}$ ($b\in\{0,1,2,3\}$) and the $10$ evaluation pairs $\bigl(O(k),V(k)\bigr)$ for $k\in\{0,\ldots,9\}$. (Since $\deg(O)\le 6$, the prover computes $O(0),\ldots,O(6)$ directly and evaluates $O(7),O(8),O(9)$ via degree-6 Lagrange interpolation.) The verifier draws a fresh Fiat--Shamir challenge $x\in\F$, and the prover transmits the single interpolated stripe $d=d(x)\in\F^{L_s}$ together with the linking blind $\rho$ for~\eqref{eq:link} using combined block weights $\bigl(L_0(x)\beta_0,\ldots,L_3(x)\beta_{27},\beta_{\rm tail}\bigr)$ across the $b_{\rm resp}=31$ response blocks.

\lead{4. Verification}
The verifier checks all three terminal relations of~\eqref{eq:terminal} via:
(a)~the direct auxiliary scalar equation $r_bG=K_3+eK_4+e^2A$;
(b)~the response link~\eqref{eq:link} on $(d\Vert z_{\rm tail}\Vert r_z)$ over $b_{\rm resp}=31$ blocks under the Lagrange-combined weights;
(c)~stripe opening consistency $\ip{d}{E[0..L_s]}=\sum_{b=0}^3 L_b(x)C_b^{\rm st}$;
(d)~degree-6 opening consistency $O(k)=\sum_{r=0}^6 L^{(7)}_r(k)O(r)$ for $k\in\{7,8,9\}$;
(e)~evaluation consistency at $x$: computing $(O_x,V_x)$ from~\eqref{eq:stripe_o}--\eqref{eq:stripe_v} using $(x,d)$ and checking $O_x=\sum_{k=0}^9 L^{(10)}_k(x)O(k)$ and $V_x=\sum_{k=0}^9 L^{(10)}_k(x)V(k)$; and
(f)~endpoint sum consistency:
\begin{gather*}
 \sum_{b=0}^3 O(b)-3\,C_{\rm tail}=\mathrm{open},\\
 \sum_{b=0}^3 V(b)-3\bigl(q_0G+e\,\Lambda(\mathrm{fixed})\bigr)=\mathrm{goal}.
\end{gather*}

\subsection{Soundness and Zero-Knowledge Simulation}\label{app:stripe_proof}

\begin{lemma}[Stripe-Compression Soundness]\label{lem:stripe_sound}
Conditioned on pre-draw recovery of block openings $\{u_{j,h},u_{a,h}\}$ (Lemma~\ref{lem:recovery}) and commitment binding, if the stripe-compressed verifier accepts, then the uncompressed recovered response $z^*=a+e\sum_j\pi_j v_j$ and scalar $r_b$ satisfy all three terminal equations~\eqref{eq:terminal}, except with probability at most $(b_{\rm resp}+8)/p$ (where $b_{\rm resp}=31$).
\end{lemma}
\begin{proof}
Check~(a) enforces the third equation of~\eqref{eq:terminal} directly. Let $s_b^*\in\F^{L_s}$ ($b\in\{0,1,2,3\}$) and $z_{\rm tail}^*$ denote the stripes and tail of the uncompressed recovered vector $z^*$, and write $d^*(x)=\sum_{b=0}^3 L_b(x)s_b^*$. In the response-link check~(b), the right-hand side of~\eqref{eq:link} opens to the block combination of $\bigl(d^*(x)\Vert z_{\rm tail}^*\Vert r_z^*\bigr)$. If $d\ne d^*(x)$ or $z_{\rm tail}\ne z_{\rm tail}^*$, the discrepancy vanishes at $\beta$ with probability at most $(b_{\rm resp}-1)/p$ or violates commitment binding. Hence $d=d^*(x)$ and $z_{\rm tail}=z_{\rm tail}^*$.

Because the prover fixed all $10$ points $\{O(k)\}$ and $\{V(k)\}$ prior to $x$, check~(d) ensures that $\{O(k)\}_{k=0}^9$ are the evaluations of a unique polynomial $\widetilde O(X)$ of degree at most $6$, while $\{V(k)\}_{k=0}^9$ define a unique polynomial $\widetilde V(X)$ of degree at most $9$. Let $O^*(X)$ and $V^*(X)$ denote the true degree-6 and degree-9 polynomials defined by~\eqref{eq:stripe_o}--\eqref{eq:stripe_v} on $d^*(X)$. Check~(e) verifies $\widetilde O(x)=O^*(x)$ and $\widetilde V(x)=V^*(x)$ at the uniform challenge $x$ chosen after $\widetilde O,\widetilde V,O^*,V^*$ are fixed. If $\widetilde O\not\equiv O^*$ or $\widetilde V\not\equiv V^*$, equality holds at $x$ with probability at most $9/p$. Otherwise $\widetilde O\equiv O^*$ and $\widetilde V\equiv V^*$, so at nodes $b\in\{0,1,2,3\}$ we have $O(b)=\ip{\mathrm{col}_b(s_b^*)}{E}$ and $V(b)=\Phi(\mathrm{col}_b(s_b^*),e)$. By Table~\ref{tab:witness}, every gate in $Q$ and $\Lambda$ is separable across the four stripes up to the shared tail $\mathrm{fixed}$, so summing over $b\in\{0,1,2,3\}$ counts the tail four times and each stripe coordinate exactly once. Subtracting three copies of the tail contribution in check~(f) therefore enforces $\ip{z^*}{E}=\mathrm{open}$ and $\Phi(z^*,e)=\mathrm{goal}$. Taking a union bound gives failure probability at most $(b_{\rm resp}-1+9)/p=(b_{\rm resp}+8)/p$.
\end{proof}

\begin{lemma}[Stripe-Compression Zero-Knowledge Simulation in Game~3]\label{lem:stripe_zk}
In $\mathbf{Game\ 3}$ (Section~\ref{sec:zk}), after the DDH folding-mask transition and conditioned on the lazy-sampling event $\neg\mathsf{Bad}_{\rm RO}$ of Lemma~\ref{lem:stmt_sim}, sampling uniform $(z,r_z)\in\F^W\times\F$, setting $K_0=\ip{z}{E}+r_zG-eD$ and $(K_1,K_3)$ via~\eqref{eq:terminal}, deriving $s_0,\ldots,s_3,z_{\rm tail}$ from $z$, setting $C_b^{\rm st}=\ip{s_b}{E[0..L_s]}$, evaluating $(O(k),V(k))$ for $k\in\{0,\ldots,9\}$ via~\eqref{eq:stripe_o}--\eqref{eq:stripe_v}, outputting $d=\sum_{b=0}^3 L_b(x)s_b$, and setting $\{B_{a,h}\}$ and $\rho$ from uniform block-response blinds $\{\rho_h\}$ produces a joint transcript distribution identical to that of the real stripe-compressed edit proof in the corresponding post-DDH hybrid (hence $\Delta(\mathsf{View}_{\rm hyb},\mathsf{View}_{\rm sim})\le\Pr[\mathsf{Bad}_{\rm RO}]$).
\end{lemma}
\begin{proof}
Fix any valid folded edit witness $(v,r_v)$ satisfying $D=\ip{v}{E}+r_vG$ and~\eqref{eq:terminal}, together with the pre-sampled challenges $(e,x,\beta,\nu)$ and post-DDH uniform $(K_2,K_4,r_b)$. Compare the two joint distributions over $(K_0,K_1,K_3,z,r_z)$:
\begin{align*}
 \mathsf{Real}:&\quad (a,r_a)\leftarrow\F^W\times\F,\quad K_0=\ip{a}{E}+r_aG,\\
               &\quad (z,r_z)=(a+ev,\,r_a+er_v);\\
 \mathsf{Sim}:&\quad (z,r_z)\leftarrow\F^W\times\F,\quad K_0=\ip{z}{E}+r_zG-eD.
\end{align*}
Because $D=\ip{v}{E}+r_vG$, the variable substitution $(a,r_a)=(z-ev,\,r_z-er_v)$ is a bijection on $\F^W\times\F$ under which $\ip{a}{E}+r_aG=\ip{z}{E}+r_zG-eD$ identically, and $(K_1,K_3)$ are uniquely determined by~\eqref{eq:terminal} from $(z,r_z,r_b,e,K_2,K_4,C,A)$ in both experiments. Consequently, the joint distribution of $(K_0,\ldots,K_4,z,r_z,r_b)$ is identical in $\mathsf{Real}$ and $\mathsf{Sim}$. Since every subsequent stripe message—$z_{\rm tail}$, $C_b^{\rm st}$, $\{(O(k),V(k))\}_{k=0}^9$, and $d(x)$—is the same deterministic function of $(z,e,x)$ and public bases, their joint distribution with $(K_0,\ldots,K_4,z,r_z,r_b)$ also matches identically. Finally, conditioned on the uniform data-block blinds $\{r^{\rm enc}_{j,h}\}$, the affine bijection $r^{\rm enc}_{a,h}\mapsto\rho_h=r^{\rm enc}_{a,h}+e\sum_j\pi_j r^{\rm enc}_{j,h}$ preserves the exact joint distribution of $(\{B_{j,h}\},\{B_{a,h}\},\rho)$ under the Lagrange-combined stripe weights $L_b(x)\beta_h$ in~\eqref{eq:link}, while Lemma~\ref{lem:stmt_sim} maps the final $s'$ RS blinding blocks bijectively onto the $s'$ opened evaluations. Computational indistinguishability from the real execution then follows from the single folding-mask DDH transition and the pre-programming bound of Appendix~\ref{sec:zk}.
\end{proof}

\section{Supplementary Evaluation Figures and Tables}\label{app:eval}
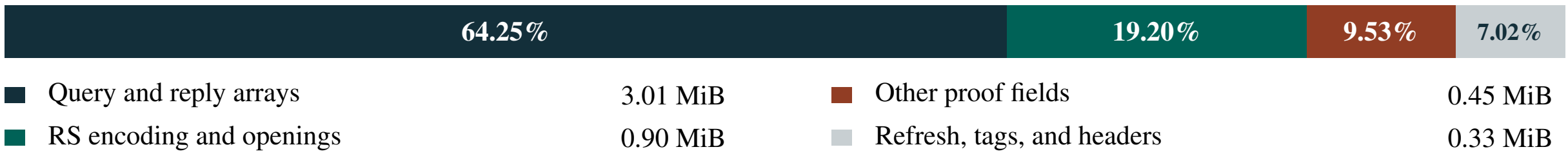
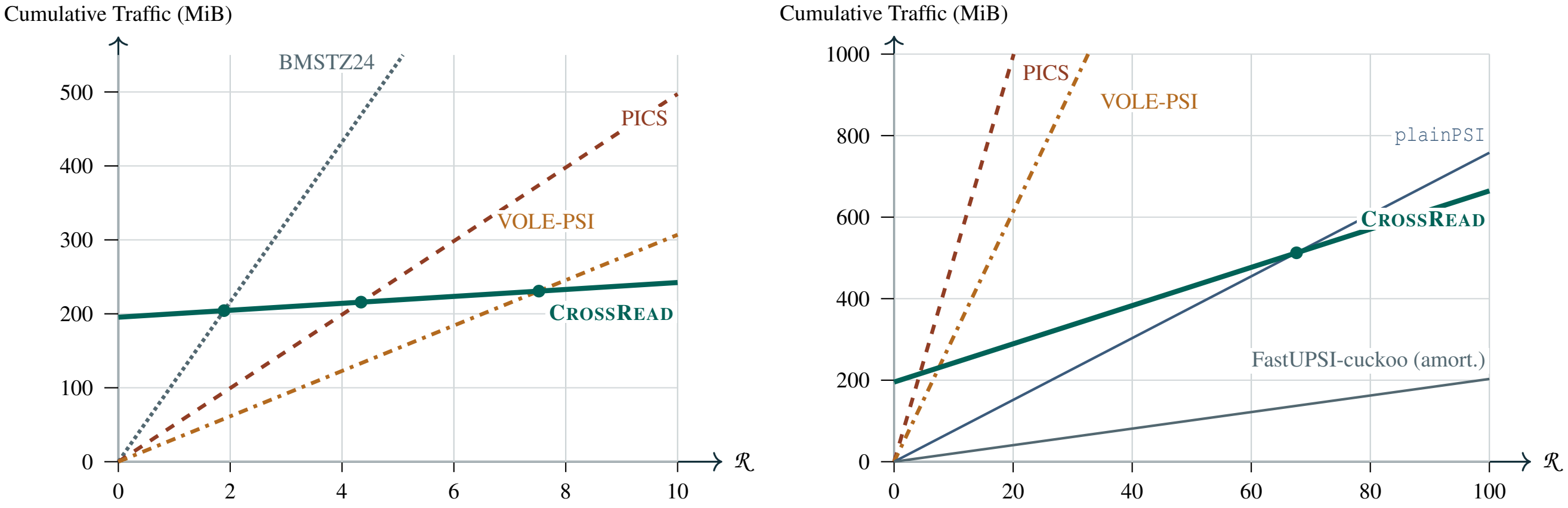
\begin{figure*}[t]
\centering
\begin{tikzpicture}[x=.16cm,y=1cm,font=\small]
\fill[ink] (0,0) rectangle (64.2498,.54);
\fill[pine] (64.2498,0) rectangle (83.4506,.54);
\fill[rust] (83.4506,0) rectangle (92.9795,.54);
\fill[soft!32] (92.9795,0) rectangle (100,.54);
\foreach \x/\txt in {32.125/{64.25\%},73.85/{19.20\%},88.215/{9.53\%}}
  \node[text=white,font=\footnotesize\bfseries] at (\x,.27) {\txt};
\node[text=ink,font=\scriptsize\bfseries] at (96.49,.27) {7.02\%};
\foreach \x/\y/\clr/\what/\amount in {
 0/-.38/ink/{Query and reply arrays}/{3.01 MiB},
 0/-.82/pine/{RS encoding and openings}/{0.90 MiB},
 53/-.38/rust/{Other proof fields}/{0.45 MiB},
 53/-.82/soft!32/{Refresh, tags, and headers}/{0.33 MiB}}
 {
 \fill[\clr] (\x,\y-.08) rectangle ++(1.3,.16);
 \node[anchor=west,font=\footnotesize] at (\x+2,\y) {\what};
 \node[anchor=east,font=\footnotesize] at (\x+47,\y) {\amount};
 }
\end{tikzpicture}
\caption{Communication breakdown for one \crd{} update (4.69~MiB total, including 1.35~MiB of proofs).}
\label{fig:bytes}
\end{figure*}

\begin{figure*}[t]
\centering
\begin{tikzpicture}[font=\scriptsize]
\begin{scope}[x=1.0cm,y=0.175cm]
\draw[->,semithick,draw=ink] (0,0) -- (8.8,0);
\draw[->,semithick,draw=ink] (0,0) -- (0,23.5) node[above] {Latency (s)};
\foreach \y in {0,5,10,15,20} {
  \draw[soft!25] (0,\y) -- (8.5,\y);
  \draw (0,\y) -- (-0.12,\y) node[left] {\y};
}
\foreach \gx/\lbl/\crv/\volv/\picsv/\sp in {
  1.5/{LAN}/3.84/4.74/8.37/{2.2$\times$},
  4.3/{WAN-200}/5.85/9.92/13.67/{2.3$\times$},
  7.1/{WAN-50}/5.96/14.39/18.83/{3.2$\times$}
}{
  \fill[pine] (\gx-0.90,0) rectangle (\gx-0.36,\crv);
  \node[above,font=\scriptsize\bfseries,text=pine] at (\gx-0.63,\crv+0.1) {\crv};
  \fill[ochre] (\gx-0.27,0) rectangle (\gx+0.27,\volv);
  \node[above,font=\scriptsize,text=ochre] at (\gx-0.02,\volv+0.1) {\volv};
  \fill[rust] (\gx+0.36,0) rectangle (\gx+0.90,\picsv);
  \node[above,font=\scriptsize,text=rust] at (\gx+0.63,\picsv+0.1) {\picsv};
  \node[below,font=\footnotesize] at (\gx,-0.6) {\lbl};
  \node[above,font=\scriptsize\bfseries,text=ink] at (\gx,\picsv+2.0) {\sp};
}
\fill[pine]  (0.35,20.5) rectangle (0.70,21.7); \node[right] at (0.76,21.1) {\textbf{\crd{}}};
\fill[ochre] (2.45,20.5) rectangle (2.80,21.7); \node[right] at (2.86,21.1) {VOLE-PSI};
\fill[rust]  (4.45,20.5) rectangle (4.80,21.7); \node[right] at (4.86,21.1) {PICS};
\node[below,font=\footnotesize\bfseries] at (4.3,-3.6) {(a) High- and medium-bandwidth links};
\end{scope}
\begin{scope}[xshift=10.2cm,x=1.0cm,y=0.0367cm]
\draw[->,semithick,draw=ink] (0,0) -- (3.6,0);
\draw[->,semithick,draw=ink] (0,0) -- (0,112) node[above] {Latency (s)};
\foreach \y in {0,25,50,75,100} {
  \draw[soft!25] (0,\y) -- (3.3,\y);
  \draw (0,\y) -- (-0.12,\y) node[left] {\y};
}
\fill[pine]  (0.76,0) rectangle (1.32,11.75);
\node[above,font=\scriptsize\bfseries,text=pine] at (1.04,12.5) {11.8};
\fill[ochre] (1.42,0) rectangle (1.98,59.80);
\node[above,font=\scriptsize,text=ochre] at (1.70,60.8) {59.8};
\fill[rust]  (2.08,0) rectangle (2.64,94.61);
\node[above,font=\scriptsize,text=rust] at (2.36,95.6) {94.6};
\node[below,font=\footnotesize] at (1.70,-2.8) {WAN-5};
\node[above,font=\scriptsize\bfseries,text=ink] at (1.70,104.5) {8.1$\times$};
\node[below,font=\footnotesize\bfseries] at (1.70,-17.2) {(b) Low-bandwidth link};
\end{scope}
\end{tikzpicture}
\caption{Eight-thread per-update latency comparison ($w=2^{18}$, $m=32$). Labels above each group show \crd{}'s speedup over PICS ($2.18\times$--$8.05\times$; $1.23\times$--$5.09\times$ over VOLE-PSI).}
\label{fig:wanbars}
\end{figure*}
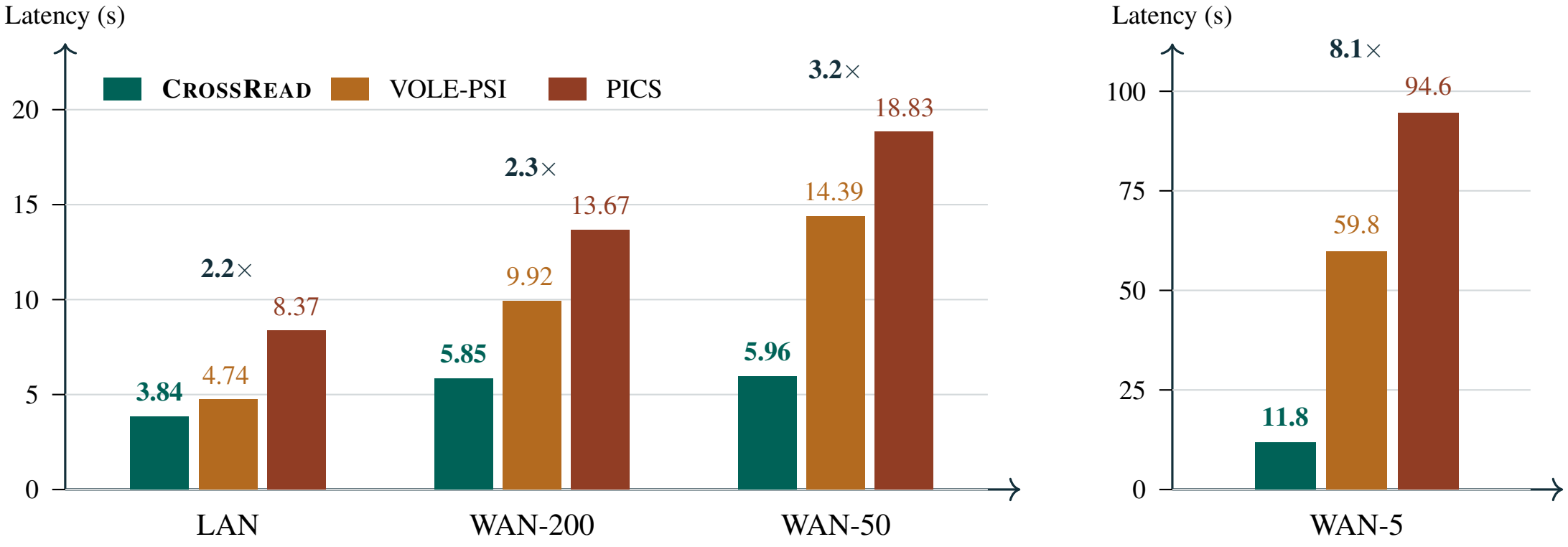

\begin{figure*}[t]
\centering
\begin{tikzpicture}[x=1.0cm,font=\scriptsize]
\begin{scope}[xshift=0cm]
\def\pw{6.1}
\def\ph{3.5}
\draw[->,semithick,draw=ink] (0,0) -- (\pw+0.25,0) node[right] {$t$};
\draw[->,semithick,draw=ink] (0,0) -- (0,\ph+0.25) node[above] {Active Log Entries};
\foreach \x/\lbl in {0/0, 1.525/128, 3.05/256, 4.575/384, 6.1/512} {
  \draw (\x,0) -- (\x,-0.09) node[below] {\lbl};
}
\foreach \y/\lbl in {0/0, 0.875/4k, 1.75/8k, 2.625/12k, 3.5/16k} {
  \draw[soft!22] (0,\y) -- (\pw,\y);
  \draw (0,\y) -- (-0.09,\y) node[left] {\lbl};
}
\draw[densely dotted,semithick,draw=soft] (0,1.792) -- (\pw,1.792);
\node[above left,text=soft] at (\pw,1.81) {$L_{\max}/2 = 8{,}192$};
\draw[dashed,semithick,draw=rust] (0,3.50) -- (\pw,3.50);
\node[below left,text=rust] at (\pw,3.48) {$L_{\max}=16{,}384$};
\draw[very thick,draw=pine]
  (0.01,0.007) -- (0.38,0.203) -- (0.76,0.408) -- (1.14,0.597) -- (1.53,0.774)
  -- (1.91,0.935) -- (2.29,1.083) -- (2.67,1.205) -- (3.05,1.317) -- (3.43,1.421)
  -- (3.81,1.513) -- (4.19,1.603) -- (4.58,1.663) -- (4.96,1.711) -- (5.34,1.751)
  -- (5.72,1.768) -- (6.10,1.770);
\draw[thick,dashed,draw=slate]
  (0.01,0.004) -- (0.38,0.196) -- (0.76,0.400) -- (1.14,0.585) -- (1.53,0.756)
  -- (1.91,0.909) -- (2.29,1.058) -- (2.67,1.190) -- (3.05,1.307) -- (3.43,1.416)
  -- (3.81,1.499) -- (4.19,1.570) -- (4.58,1.631) -- (4.96,1.685) -- (5.34,1.723)
  -- (5.72,1.763) -- (6.10,1.772);
\draw[very thick,draw=pine] (0.25,2.84) -- (0.70,2.84); \node[right,text=ink] at (0.75,2.84) {$L_0(t)$};
\draw[thick,dashed,draw=slate] (0.25,2.45) -- (0.70,2.45); \node[right,text=ink] at (0.75,2.45) {$L_1(t)$};
\node[font=\footnotesize\bfseries] at (\pw/2,-0.75) {(a) Difference-log occupancy};
\end{scope}
\begin{scope}[xshift=8.2cm]
\def\pw{6.1}
\def\ph{3.5}
\draw[->,semithick,draw=ink] (0,0) -- (\pw+0.25,0) node[right] {$t$};
\draw[->,semithick,draw=ink] (0,0) -- (0,\ph+0.25) node[above] {Latency (s)};
\foreach \x/\lbl in {0/0, 1.525/128, 3.05/256, 4.575/384, 6.1/512} {
  \draw (\x,0) -- (\x,-0.09) node[below] {\lbl};
}
\foreach \y/\lbl in {0/0, 0.875/2, 1.75/4, 2.625/6, 3.5/8} {
  \draw[soft!22] (0,\y) -- (\pw,\y);
  \draw (0,\y) -- (-0.09,\y) node[left] {\lbl};
}
\draw[semithick,densely dashed,draw=pine!65]
  (0.19,2.214) -- (0.57,2.275) -- (0.95,2.700) -- (1.33,2.647)
  -- (1.72,2.441) -- (2.10,2.271) -- (2.48,2.219) -- (2.86,2.052)
  -- (3.24,2.175) -- (3.62,2.201) -- (4.00,2.293) -- (4.38,2.660)
  -- (4.77,2.328) -- (5.15,2.254) -- (5.53,2.205) -- (5.91,2.258);
\draw[very thick,draw=pine]
  (0.19,1.956) -- (0.57,1.986) -- (0.95,2.000) -- (1.33,2.166)
  -- (1.72,2.184) -- (2.10,2.044) -- (2.48,1.986) -- (2.86,1.956)
  -- (3.24,2.000) -- (3.62,1.986) -- (4.00,2.004) -- (4.38,2.192)
  -- (4.77,2.052) -- (5.15,2.009) -- (5.53,2.000) -- (5.91,2.013);
\draw[very thick,draw=slate]
  (0.19,0.504) -- (0.57,0.499) -- (0.95,0.508) -- (1.33,0.499)
  -- (1.72,0.508) -- (2.10,0.504) -- (2.48,0.516) -- (2.86,0.512)
  -- (3.24,0.560) -- (3.62,0.530) -- (4.00,0.551) -- (4.38,0.547)
  -- (4.77,0.543) -- (5.15,0.525) -- (5.53,0.525) -- (5.91,0.565);
\draw[very thick,draw=pine] (0.25,3.21) -- (0.70,3.21); \node[right,text=ink] at (0.75,3.21) {Update median};
\draw[semithick,densely dashed,draw=pine!65] (0.25,2.86) -- (0.70,2.86); \node[right,text=ink] at (0.75,2.86) {Update p95};
\draw[very thick,draw=slate] (0.25,1.19) -- (0.70,1.19); \node[right,text=ink] at (0.75,1.19) {Incremental verify};
\node[font=\footnotesize\bfseries] at (\pw/2,-0.75) {(b) Per-update and audit latency};
\end{scope}
\end{tikzpicture}
\caption{Continuous 512-update two-container LAN rotation (14 threads, 4,101 frames, 2,595.42~MiB archive). Panel~(a) plots $L_0(t),L_1(t)$ every 32 epochs; panel~(b) plots exact non-overlapping 32-update bucket medians and 95th percentiles (no smoothing; first update bucket excludes the epoch-1 registration boundary).}
\label{fig:rotation512}
\end{figure*}
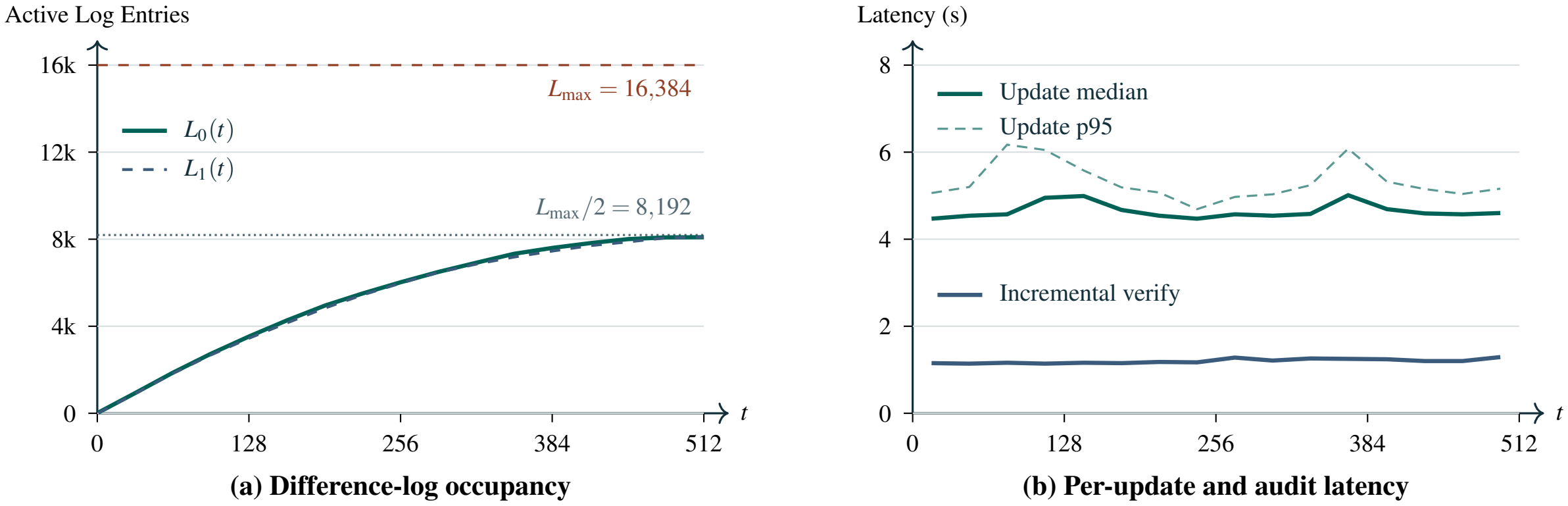

This appendix collects the supplementary breakdown charts and optimization ablation table referenced from Section~\ref{sec:eval}: the per-update byte breakdown (Figure~\ref{fig:bytes}), projected cumulative communication crossover curves (Figure~\ref{fig:crossover}), eight-thread latency bar charts (Figure~\ref{fig:wanbars}), reference-versus-optimized thread scaling and full-window continuation (Table~\ref{tab:scaling}), empirical universe scaling curves (Figure~\ref{fig:univscale}), and the continuous 512-update rotation trace (Figure~\ref{fig:rotation512}).

\begin{figure*}[t]
\centering
\begin{tikzpicture}[font=\scriptsize]
\begin{scope}[x=0.62cm,y=0.0082cm]
  \draw[->,semithick,draw=ink] (0,0) -- (10.8,0) node[right] {$\mathcal{R}$};
  \draw[->,semithick,draw=ink] (0,0) -- (0,575) node[above] {Cumulative Traffic (MiB)};
  \foreach \x in {0,2,4,6,8,10} {
    \draw[soft!30] (\x,0) -- (\x,550);
    \draw (\x,0) -- (\x,-14) node[below] {\x};
  }
  \foreach \y in {0,100,200,300,400,500} {
    \draw[soft!25] (0,\y) -- (10,\y);
    \draw (0,\y) -- (-0.25,\y) node[left] {\y};
  }
  \draw[very thick,draw=soft,densely dotted] (0,0) -- (5.09,550);
  \node[anchor=south west,fill=white,inner sep=1pt,text=soft] at (2.8,525) {BMSTZ24};
  \draw[very thick,draw=rust,dashed] (0,0) -- (10,497.3);
  \node[anchor=east,fill=white,inner sep=1pt,text=rust] at (9.9,465) {PICS};
  \draw[very thick,draw=ochre,dash dot] (0,0) -- (10,306.9);
  \node[anchor=west,fill=white,inner sep=1pt,text=ochre] at (6.7,325) {VOLE-PSI};
  \draw[ultra thick,draw=pine] (0,195.41) -- (10,242.31);
  \node[anchor=north east,fill=white,inner sep=1pt,text=pine] at (10.0,218) {\textbf{\crd{}}};
  \fill[pine] (1.89,204.3) circle (2pt);
  \fill[pine] (4.34,215.8) circle (2pt);
  \fill[pine] (7.52,230.7) circle (2pt);
  \node[below,font=\footnotesize] at (5.0,-68) {(a) Short horizon ($\mathcal{R}\le 10$): break-even at 2, 5, 8};
\end{scope}
\begin{scope}[xshift=8.6cm,x=0.066cm,y=0.00451cm]
  \draw[->,semithick,draw=ink] (0,0) -- (107,0) node[right] {$\mathcal{R}$};
  \draw[->,semithick,draw=ink] (0,0) -- (0,1045) node[above] {Cumulative Traffic (MiB)};
  \foreach \x in {0,20,40,60,80,100} {
    \draw[soft!30] (\x,0) -- (\x,1000);
    \draw (\x,0) -- (\x,-26) node[below] {\x};
  }
  \foreach \y in {0,200,400,600,800,1000} {
    \draw[soft!25] (0,\y) -- (100,\y);
    \draw (0,\y) -- (-2.2,\y) node[left] {\y};
  }
  \draw[very thick,draw=rust,dashed] (0,0) -- (20.1,1000);
  \node[anchor=west,fill=white,inner sep=1pt,text=rust] at (21,955) {PICS};
  \draw[very thick,draw=ochre,dash dot] (0,0) -- (32.6,1000);
  \node[anchor=west,fill=white,inner sep=1pt,text=ochre] at (34,885) {VOLE-PSI};
  \draw[thick,draw=slate] (0,0) -- (100,758);
  \node[anchor=south east,fill=white,inner sep=1pt,text=slate] at (100,770) {\code{plainPSI}};
  \draw[ultra thick,draw=pine] (0,195.41) -- (100,664.41);
  \node[anchor=north east,fill=white,inner sep=1pt,text=pine] at (100,625) {\textbf{\crd{}}};
  \draw[thick,draw=soft] (0,0) -- (100,203);
  \node[anchor=south east,fill=white,inner sep=1pt,text=soft] at (100,215) {FastUPSI-cuckoo (amort.)};
  \fill[pine] (67.6,512.5) circle (2pt);
  \node[below,font=\footnotesize] at (50,-124) {(b) Long horizon ($\mathcal{R}\le 100$): \code{plainPSI} break-even at 68};
\end{scope}
\end{tikzpicture}
\caption{Projected cumulative communication over $\mathcal{R}$ updates ($w=2^{18}$, $m=32$) under the conservative update-only baseline count.}
\label{fig:crossover}
\end{figure*}

\clearpage

\begin{table*}[t]
\centering\footnotesize
\setlength{\tabcolsep}{3.5pt}
\caption{Parallel scaling of \crd{} on LAN (reference vs.\ optimized build) and synthetic full-window continuation at update 512 ($L_0=16{,}384$, $L_1=16{,}368$, 65,504 sparse visits).}
\label{tab:scaling}
\begin{tabular*}{\linewidth}{@{\extracolsep{\fill}}rrrrrrrr@{}}
\toprule
 & \multicolumn{3}{c}{Reference Build (LAN)} & \multicolumn{3}{c}{Optimized Build (LAN)} & Window-512 (Opt.) \\
\cmidrule(lr){2-4}\cmidrule(lr){5-7}\cmidrule(l){8-8}
Threads & Reg. (s) & Update (s) & Verify (s) & Reg. (s) & Update (s) & Verify (s) & Prove / Verify (s) \\
\midrule
1  & 428.00 & 20.77 & 4.38 & 364.62 & 16.00 & 3.69 & --- \\
4  & 130.39 &  8.28 & 2.03 & 109.80 &  5.11 & 1.22 & --- \\
8  & 105.03 &  7.23 & 1.98 &  73.56 &  3.84 & 0.92 & 2.24 / 0.92 \\
14 &  81.53 &  6.31 & 1.73 &  66.34 &  3.68 & 0.96 & 2.21 / 0.92 \\
\bottomrule
\end{tabular*}
\end{table*}

\begin{figure*}[t]
\centering
\begin{tikzpicture}[x=1.0cm,font=\scriptsize]
\begin{scope}[xshift=0cm]
\def\pw{6.1}
\def\ph{3.5}
\draw[->,semithick,draw=ink] (0,0) -- (\pw+0.25,0) node[right] {$N$};
\draw[->,semithick,draw=ink] (0,0) -- (0,\ph+0.25) node[above] {Traffic (MiB, log scale)};
\foreach \x/\lbl in {0.6/$2^{16}$, 2.3/$2^{18}$, 4.0/$2^{20}$, 5.7/$2^{22}$} {
  \draw (\x,0) -- (\x,-0.09) node[below] {\lbl};
}
\foreach \y/\lbl in {0/1, 0.875/4, 1.75/16, 2.625/64, 3.5/256} {
  \draw[soft!22] (0,\y) -- (\pw,\y);
  \draw (0,\y) -- (-0.09,\y) node[left] {\lbl};
}
\draw[very thick,dashed,draw=rust] (0.6,1.556) -- (2.3,1.826) -- (4.0,2.466) -- (5.7,3.136);
\foreach \x/\y in {0.6/1.556, 2.3/1.826, 4.0/2.466, 5.7/3.136} {
  \fill[rust] (\x,\y) circle (2.2pt);
}
\node[above,text=rust] at (0.65,1.60) {11.8};
\node[above,text=rust] at (2.25,1.87) {18.0};
\node[below right,text=rust] at (3.98,2.42) {49.7};
\node[above left,text=rust] at (5.75,3.17) {143.8};
\draw[very thick,draw=pine] (0.6,0.308) -- (2.3,0.617) -- (4.0,0.975) -- (5.7,1.369);
\foreach \x/\y in {0.6/0.308, 2.3/0.617, 4.0/0.975, 5.7/1.369} {
  \fill[pine] (\x,\y) circle (2.2pt);
}
\node[above,text=pine] at (0.65,0.35) {1.63};
\node[below right,text=pine] at (2.22,0.57) {2.66};
\node[below right,text=pine] at (3.92,0.93) {4.69};
\node[below,text=pine] at (5.70,1.31) {8.75};
\draw[<->,semithick,draw=ink] (5.7,1.46) -- (5.7,3.03);
\node[left,text=ink,font=\scriptsize\bfseries] at (5.64,2.24) {$16.4\times$};
\draw[very thick,dashed,draw=rust] (0.20,3.26) -- (0.65,3.26); \node[right,text=ink] at (0.70,3.26) {PICS ($O(w)$)};
\draw[very thick,draw=pine] (0.20,2.90) -- (0.65,2.90); \node[right,text=ink] at (0.70,2.90) {\crd{} ($O(\sqrt{N})$)};
\node[font=\footnotesize\bfseries] at (\pw/2,-0.75) {(a) Communication};
\end{scope}
\begin{scope}[xshift=8.2cm]
\def\pw{6.1}
\def\ph{3.5}
\draw[->,semithick,draw=ink] (0,0) -- (\pw+0.25,0) node[right] {$N$};
\draw[->,semithick,draw=ink] (0,0) -- (0,\ph+0.25) node[above] {LAN Time (s, log scale)};
\foreach \x/\lbl in {0.6/$2^{16}$, 2.3/$2^{18}$, 4.0/$2^{20}$, 5.7/$2^{22}$} {
  \draw (\x,0) -- (\x,-0.09) node[below] {\lbl};
}
\foreach \y/\lbl in {0/0.25, 0.875/1, 1.75/4, 2.625/16, 3.5/64} {
  \draw[soft!22] (0,\y) -- (\pw,\y);
  \draw (0,\y) -- (-0.09,\y) node[left] {\lbl};
}
\draw[very thick,dashed,draw=rust] (0.6,1.127) -- (2.3,1.300) -- (4.0,2.374) -- (5.7,3.369);
\foreach \x/\y in {0.6/1.127, 2.3/1.300, 4.0/2.374, 5.7/3.369} {
  \fill[rust] (\x,\y) circle (2.2pt);
}
\node[below,text=rust] at (0.65,1.08) {1.49};
\node[below,text=rust] at (2.35,1.25) {1.96};
\node[above left,text=rust] at (4.00,2.42) {10.8};
\node[left,text=rust] at (5.58,3.35) {52.0};
\draw[very thick,draw=pine] (0.6,1.384) -- (2.3,1.570) -- (4.0,1.912) -- (5.7,2.292);
\foreach \x/\y in {0.6/1.384, 2.3/1.570, 4.0/1.912, 5.7/2.292} {
  \fill[pine] (\x,\y) circle (2.2pt);
}
\node[above,text=pine] at (0.65,1.43) {2.24};
\node[above,text=pine] at (2.25,1.62) {3.01};
\node[below right,text=pine] at (3.95,1.87) {5.17};
\node[below,text=pine] at (5.70,2.24) {9.43};
\draw[thick,dotted,draw=slate] (0.6,0.542) -- (2.3,0.702) -- (4.0,1.005) -- (5.7,1.490);
\foreach \x/\y/\v in {0.6/0.542/0.59, 2.3/0.702/0.76, 4.0/1.005/1.23, 5.7/1.490/2.65} {
  \fill[slate] (\x,\y) circle (1.9pt);
  \node[below,text=slate] at (\x,\y-0.04) {\v};
}
\draw[<->,semithick,draw=ink] (5.7,2.39) -- (5.7,3.27);
\node[left,text=ink,font=\scriptsize\bfseries] at (5.56,2.80) {$5.51\times$};
\draw[very thick,dashed,draw=rust] (0.20,3.26) -- (0.65,3.26); \node[right,text=ink] at (0.70,3.26) {PICS (8t)};
\draw[very thick,draw=pine] (0.20,2.92) -- (0.65,2.92); \node[right,text=ink] at (0.70,2.92) {\crd{} update};
\draw[thick,dotted,draw=slate] (0.20,2.58) -- (0.65,2.58); \node[right,text=ink] at (0.70,2.58) {\crd{} verify};
\node[font=\footnotesize\bfseries] at (\pw/2,-0.75) {(b) Eight-thread LAN latency};
\end{scope}
\end{tikzpicture}
\caption{Empirical scaling across $N\in\{2^{16},\ldots,2^{22}\}$ ($w=N/4$, $m=32$, 8 threads, LAN). Measured \crd{} update traffic closely follows $C(N)\approx 0.621 + 0.00397\sqrt{N}$~MiB while PICS scales linearly in $w$.}
\label{fig:univscale}
\end{figure*}
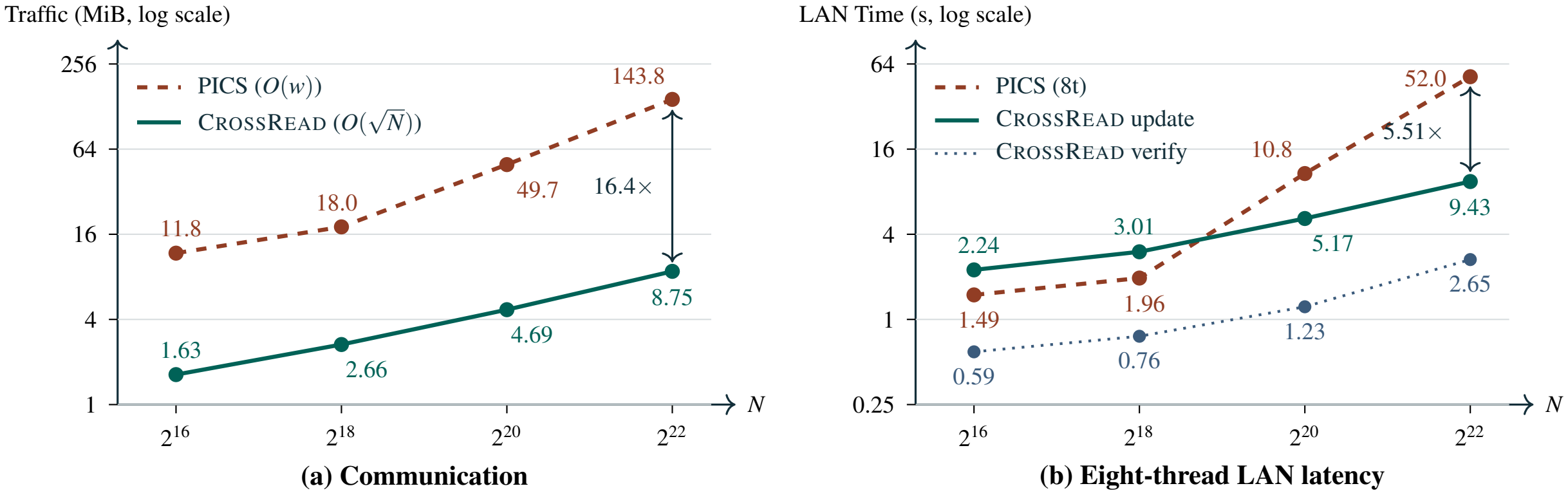

\end{document}